\pdfoutput=1
\documentclass[a4paper,reqno]{amsart}

\usepackage[T1]{fontenc}
\usepackage{graphicx} 
\usepackage[utf8]{inputenc}

\usepackage[pdftex,linkcolor=black,pdfborder={0 0 0}]{hyperref} 

\usepackage{tikz,pgfplots}
\usetikzlibrary{patterns}
\usetikzlibrary{positioning}
\usetikzlibrary{arrows.meta, decorations.markings, bending}
\usetikzlibrary {arrows.meta,bending}
\usetikzlibrary{decorations.pathmorphing}
\usetikzlibrary{patterns.meta}
\usetikzlibrary{patterns}
\usepackage{tikz-3dplot}

\usepackage{bm}

\usepackage{braket}
\usepackage{bbold}
\usepackage{wrapfig}
\usepackage{float}
\usepackage{soul} 
\usepackage{ulem} 

\usepackage{calrsfs}
\DeclareMathAlphabet{\pazocal}{OMS}{zplm}{m}{n}

\usepackage{mathrsfs} 
\usepackage[backend=biber,style=alphabetic,maxnames=9,maxalphanames=5,isbn=false,backref]{biblatex}
\DeclareFieldFormat[misc]{title}{\mkbibquote{#1}}
\DeclareFieldFormat[book]{title}{\mkbibquote{#1}}
\DeclareFieldFormat{journaltitle}{\mkbibitalic{#1}}
\DeclareFieldFormat{booktitle}{\mkbibitalic{#1}}

\usepackage{graphicx} 
\usepackage{calc} 
\usepackage{enumitem} 

\usepackage[english]{babel}

\usepackage{wrapfig}
\usepackage{amsmath}
\usepackage{amssymb}
\usepackage[dvipsnames]{xcolor}
\usepackage{amsthm}
\usepackage{ytableau}
\usepackage{relsize}
\usepackage{mathtools}

\usepackage{cancel}

\usepackage{caption}
\usepackage{subcaption}

\usepackage{cleveref}
\crefname{lemma}{Lemma}{Lemmas}
\crefname{proposition}{Proposition}{Propositions}
\crefname{definition}{Definition}{Definitions}
\crefname{theorem}{Theorem}{Theorems}
\crefname{corollary}{Corollary}{Corollaries}
\crefname{conjecture}{Conjecture}{Conjectures}
\crefname{claim}{Claim}{Claims}
\crefname{section}{Section}{Sections}
\crefname{appendix}{Appendix}{Appendices}
\crefname{figure}{Fig.}{Figs.}
\crefname{table}{Table}{Tables}

\usepackage[a4paper, left=25mm, right=20mm, top=25mm, bottom=30mm, marginpar=25mm]{geometry} 

\usepackage[protrusion=true,expansion=true]{microtype} 

\usepackage{mathtools}

\hypersetup{ 	
pdfsubject = {},
pdftitle = {},
pdfauthor = {}
}

\usepackage[foot]{amsaddr}
\usepackage{comment}
\newtheorem{definition}{Definition}[section]

\newtheorem{theorem}{Theorem}[section]
\newtheorem{corollary}{Corollary}[section]
\newtheorem{lemma}{Lemma}[section]

\newcommand{\eat}[1]{} 

\newcommand{\partition}[1]{\buildrel #1\over\vdash}

\newcommand{\N}{\mathbb{N}}

\newcommand{\Co}{\mathbb{C}}
\newcommand{\SU}{\mathrm{SU}}

\newcommand{\C}{\pazocal{C}}
\newcommand{\E}{\mathcal{E}}

\newcommand{\Del}{\mathrm{Del}}

\newcommand{\hyp}[5]{{}_{#1}F_{#2}
\left(\begin{matrix}#3\\#4\end{matrix};#5\right)}

\DeclareMathOperator{\spn}{span}
\DeclareMathOperator{\supp}{supp}
\DeclareMathOperator{\im}{im}
\DeclareMathOperator{\Tr}{Tr}
\DeclareMathOperator{\End}{End}
\newcommand{\sym}[2]{\mathrm{Sym}^{#1}(\mathbb{C}^{#2})}

\newcommand{\DL}{K} 
\newcommand{\DP}{q} 

\newtheorem{result}{Result}
\crefname{result}{Result}{Results}
\usepackage[breakable]{tcolorbox} 
\tcolorboxenvironment{result}{breakable,colback=black!7,colframe=black!7,boxrule=0pt,arc=0pt,left=6pt,right=6pt,top=5pt,bottom=5pt}
\newcommand{\AddRef}[1]{{\color{Plum}{[REF]}\normalcolor}} 

\title[Optimal bounds on permutation-invariant quantum error-correcting codes]{Optimal bounds on permutation-invariant quantum error-correcting codes}
\author{Thomas van Meer$^{1, 2, 6}$}
\author{Vladyslav Visnevskyi$^{5}$}
\author{Liam J. Bond$^{1,2}$}
\author{Ji\v{r}\'{i} Min\'{a}\v{r}$^{1,2}$}
\author{Maris Ozols$^{1,3,4}$}
\author{Arghavan Safavi-Naini$^{1,2}$}

\address[1]{QuSoft, Amsterdam}
\address[2]{Institute of Physics, University of Amsterdam}
\address[3]{Institute for Logic, Language and Computation, University of Amsterdam}
\address[4]{Korteweg-de Vries Institute for Mathematics, University of Amsterdam}
\address[5]{Centre for the Mathematics of Quantum Theory, University of Copenhagen}
\address[6]{Centre Européen de Sciences Quantiques, University of Strasbourg}

\email{tvanmeer@unistra.fr}
\email{vv@math.ku.dk}
\email{liam@liambond.com}
\email{j.minar@uva.nl}
\email{marozols@gmail.com}
\email{safavinaini@gmail.com}

\begin{document}

\begin{abstract}
We prove an optimal scaling law for the minimum blocklength of permutation-invariant (PI) quantum codes.
For PI codes which encode a logical system of dimension $K$ into qudits of local dimension $q$ and correct $t$ deletions, we derive a lower bound on the blocklength in terms of all three parameters and prove the existence of PI codes whose blocklength is within a constant factor of this bound.
The minimum blocklength satisfies $n_{\min}(K,q,t)=\Theta\left(\left(1+\frac{t}{q-1}\right)S_q(K,t)\right)$ where $S_q(K,t)$ is the smallest blocklength allowed by the symmetric quantum Singleton bound, a version of the quantum Singleton bound adapted to the symmetric subspace.
Through the correspondence with fixed-excitation bosonic codes, our result determines, up to constant factors, the minimum total excitation number required to encode a logical system of dimension $K$ in $q$ bosonic modes and correct $t$ losses.
\end{abstract}

\tdplotsetmaincoords{70}{110}

\maketitle
\setcounter{tocdepth}{1}
\tableofcontents

\section{Introduction}\label{ch:Intro}
\subsection{Background}

Quantum error correction protects logical information by encoding it across
several physical systems. A basic measure of the resources required is the
blocklength, the number of physical systems in the code. The quantum
Singleton bound gives a lower bound on the blocklength in terms of the code
distance and the logical and physical local system dimensions~\cite{knill1997theory,rains1999nonbinary}. For
qubit codes, there exist families in which both the distance and the number
of encoded qubits grow linearly with the blocklength~\cite{calderbank1996good}. These
results provide a benchmark for understanding the cost of imposing
additional structure on the code. Here we consider the requirement that
every codeword be invariant under permutations of the physical
systems~\cite{pollatsek2004permutationally,ouyang2014permutation}.

Permutation-invariant codes are particularly relevant to the correction of
particle loss. For any state encoded in a permutation-invariant codespace, deleting a given number of particles
leaves the same state on the surviving particles regardless of which
particles were lost. In other words, in contrast to erasure errors, only the number of such deletions matters. A permutation-invariant (PI) code that corrects
erasures can therefore correct the same number of deletions even when
their locations are unknown~\cite{Ouyang_2021_deletions}. This observation also has a
bosonic interpretation. Under the correspondence between PI codes and
fixed-excitation bosonic codes, a physical qudit deletion corresponds to
the loss of one excitation. The blocklength then gives the total excitation
number, and the local dimension of each physical qudit gives the number of
modes~\cite{aydin2025quantumerrorcorrectionsu2}.

The symmetry that makes loss locations irrelevant
confines the codewords to the symmetric subspace. At fixed physical local
dimension, the dimension of this subspace grows only polynomially with
blocklength. Under these constraints, a single logical qubit can be encoded in a
PI code that corrects \(t\) deletions using \(O(t^2)\) physical
qubits~\cite{ouyang2014permutation,aydin2025quantumerrorcorrectionsu2}.

The quadratic dependence on \(t\), however, settles only one aspect of the
blocklength problem. A larger logical dimension requires the code to
protect more orthogonal states against the same losses, while a larger
physical local dimension gives the code access to a larger symmetric
subspace. Ouyang's construction illustrates this tradeoff:
for even \(t\), it encodes a logical system of dimension \(K\) using
\((K-1)(t+1)^2\) physical qubits~\cite{ouyang2017permutation}. The same code can be
embedded in higher-dimensional physical systems, but that embedding alone
gives no reduction in blocklength. The problem addressed here is to
determine how much a larger physical local dimension can reduce the
blocklength required for a given logical dimension and number of deletions.
We provide lower bounds and matching upper bounds to quantify this tradeoff across all three parameters, and thus determine the optimal minimum blocklength of PI codes up to constant multiplicative factors.

\subsection{Overview and summary of the results}

Our main result determines, up to universal constant factors, the optimal
blocklength of a PI code as a function of its logical
dimension, its physical local dimension, and the number of errors it
corrects. We write \(n_{\min}(K,q,t)\) for the minimum number of physical
qudits of local dimension \(q\) required to encode a \(K\)-dimensional
logical system and correct \(t\) physical deletions.
We arrive at this result in three steps, which we state as \cref{res:casimir,res:lower_bound,res:scaling_law} below.

\Cref{sec:notation} introduces the error-correction conditions and the representation
theory used in the proofs. In \cref{sec:casimir_bound}, we show that if a PI code corrects
\(t\) deletions, then every traceless operator supported on its codespace has
components only at weights \(\ell \geq t+1\). The quadratic Casimir operator
of \(\SU(q)\) acts on each component of weight \(\ell\) with
eigenvalue \(\ell(\ell+q-1)\). We use this weight dependence to derive an
exact identity for the blocklength \(n\) in terms of the codespace projector
(\cref{thrm:cas_bnd_exact}), yielding the Casimir bound.

\begin{result}[Casimir bound, \cref{cor:cas_bnd}]\label{res:casimir}
    A PI code with logical dimension \(K\) and physical local dimension \(q\) that corrects \(t\) deletions has blocklength
    \[
        n > \frac{(K-1)(t+1)(t+q)}{K(q-1)}.
    \]
\end{result}

In particular, at fixed \(q\), the blocklength must grow at
least quadratically with the number of correctable deletions.
This matches the results by Kubischta and Teixeira who found that when $\DL=\DP$ and $d=2$, the minimum blocklength is always equal to 4 exactly~\cite{kubischta2026minimum}.

However, the logical dimension enters the Casimir bound only through the
factor \((K-1)/K\), which approaches one as \(K\) increases. To determine
how the required blocklength grows with \(K\), we derive two inequalities
in \cref{sec:packing_bound} which govern the regimes \(t \leq q-1\) and \(t \geq q-1\), respectively.
First, we establish the symmetric Singleton bound, which also appears in~\cite{kreindel2026bosoniclosscodesbounded}.
Next, we use a packing argument in the symmetric subspace, together with
the Casimir bound of \cref{res:casimir}. Finally, we combine these inequalities to obtain the lower
bound in our main result.

\begin{result}[Lower bound]\label{res:lower_bound}
    Let \(D_q(r)=\binom{r+q-1}{q-1}\) be the dimension of the symmetric subspace of \(r\) qudits.
    A PI code with logical dimension \(K\) and physical local dimension \(q\) that corrects \(t\) deletions satisfies the symmetric Singleton bound (\cref{thrm:sym_sing_bound}) and the packing bound (\cref{thrm:almost_optimal_scaling}):
    \[
        K D_q(t) \leq D_q(n-t)
        \qquad\text{and}\qquad
        n \geq \frac{1}{128e}\,\frac{t^2}{q-1}\,K^{1/(q-1)}.
    \]
    Consequently, with \(S_q(K,t)\) the smallest blocklength allowed by the symmetric Singleton bound (\cref{thrm:optimal_lower_bound}),
    \[
        n_{\min}(K,q,t) \geq \frac{1}{2(1+128e)}\left(1+\frac{t}{q-1}\right) S_q(K,t).
    \]
\end{result}

In \cref{ch:upper_bound}, we prove a matching upper bound using the
\(\ell^1\)-code framework of Aydin, Albert, and Barg~\cite{aydin2025quantumerrorcorrectionsu2}.
Their result guarantees the existence of a PI code whenever sufficiently
many basis states of the symmetric subspace can be chosen with the required separation between
their occupation vectors. Using a counting argument, we show that such a
choice exists at a blocklength within a universal constant factor of our
lower bound (\cref{thrm:optimal_upper_bound}). Together with \cref{res:lower_bound}, this upper bound establishes the scaling
law for \(n_{\min}(K,q,t)\), which is our main result.

\begin{result}[Scaling law, \cref{cor:optimal_scaling}]\label{res:scaling_law}
    The minimum blocklength of a PI code with logical dimension \(K\) and physical local dimension \(q\) that corrects \(t\) deletions satisfies
    \[
        n_{\min}(K,q,t)
        = \Theta\!\left(
            \left(1+\frac{t}{q-1}\right) S_q(K,t)
          \right),
    \]
    where \(S_q(K,t)\) is the smallest blocklength allowed by the symmetric Singleton bound (\cref{thrm:sym_sing_bound}) and the implicit constants are independent of \(K\), \(q\), and \(t\).
\end{result}

Thus, when \(t \leq q-1\), the symmetric Singleton bound
determines the minimum blocklength up to a constant factor. When \(t\) is
large compared with \(q-1\), the minimum blocklength exceeds the symmetric
Singleton length by a factor of order \(t/(q-1)\).

In \cref{sec:discussion}, we discuss the implications of this scaling law. In
particular, we show that correcting a fixed fraction of deletions requires
the physical local dimension to grow at least linearly with the blocklength.
Under the correspondence with fixed-excitation bosonic codes~\cite{aydin2025quantumerrorcorrectionsu2, manes2026optimaltwomodebosonicloss},
this means that correcting a fixed fraction of excitation losses requires
the number of modes to grow at least linearly with the total excitation
number. We also give the corresponding bound for spin codes and discuss
the open problem of determining the optimal constants in the blocklength
bounds.
\\
\\
\textit{Remark:} During the preparation of this manuscript we became aware of concurrent work by Zhang and Chen who obtain the optimal scaling for fixed logical dimension $\DL$~\cite{zhang2026optimallengthspermutationinvariantquantum}.
In~\cref{sec:related_work}, we discuss the overlap and differences between our results.

\section{Preliminaries}
\label{sec:notation}

\subsection{Notation and basic definitions}
Throughout the paper, we use the term \textit{local dimension} to describe the arity of a single quantum register. For instance, a qubit has local dimension $2$, a qutrit has local dimension $3$, and so on.
Qudit error-correcting codes encode a \textit{logical subspace} of dimension $\bm{\DL}$ in \textit{physical qudits} of local dimension $\bm{\DP}$.
We use the following notation and definitions throughout:
\begin{definition}
    The symmetric subspace $\sym{n}{\DP}$ of $(\Co^{\DP})^{\otimes n}$ consists of all vectors $\ket{v}$ such that $\pi\ket{v}=\ket{v}$ for any permutation $\pi\in S_n$ on $n$ elements.
    Here the group action is given by
    \begin{equation}
        \pi\ket{i_1\dots i_n}=\ket{i_{\pi^{-1}(1)}\dots i_{\pi^{-1}(n)}}.
    \end{equation}
\end{definition}

\begin{definition}\label{def:qudit_PI_codes}
    A Permutation-Invariant (PI) qudit code encoding a logical subspace of dimension $\DL$ into $n$ physical qudits of local dimension $\DP$ is a subspace of $\sym{n}{\DP}$ of dimension $\DL$.
\end{definition}

\subsection{QEC conditions and errors}
In quantum error correction (QEC) the computational space is encoded into an open system in which errors occur due to an unwanted interaction with the environment. As with any quantum evolution, an error acting on a quantum state can be described by a quantum channel, also called an error channel. The general noise model does not make any assumptions about the nature of errors: the span of Kraus operators of an error channel is called the error set, and an error can be any element of this set.

Within this general noise model, for a quantum code $\C$ to be error correcting on an error set $\E$ it must satisfy certain necessary and sufficient quantum error-correction conditions, called the Knill--Laflamme (KL) conditions \cite{gottesmansurviving, knill1997theory}:
\begin{theorem}\label{thrm:Knill--Laflamme}
    $(\C, \E)$ is a quantum error-correcting code iff $\forall \ket{\psi},\ket{\phi} \in \C, \forall E_a, E_b \in \E$:
        \begin{equation}
            \bra{\psi} E_a^{\dagger} E_b \ket{\phi} = C_{ab} \braket{\psi|\phi},
            \label{eq:Knill--Laflamme}
        \end{equation}
    where $C_{ab} \in \Co$ is a constant that only depends on $E_a$ and $E_b$ but not on $\ket{\psi}, \ket{\phi}$.
\end{theorem}
\begin{proof}
    See proof of Theorem 2.7 in \cite{gottesmansurviving}.
\end{proof}

\noindent Informally, the intuition behind this condition is that (i) orthogonal codewords should stay orthogonal even after errors are introduced so as to be detectable and distinguishable, and (ii) the errors themselves, being general linear maps, should act as unitaries when restricted to the codespace in order to be reversible.

For a quantum code $\C$ encoding $k$ logical qudits into $n$ physical qudits, we refer to $n$ as the \textit{blocklength} of this code. In this manuscript we set $k = 1$ always. 

To formalize the notion of distance of a quantum error-correcting code, we say that a multi-qudit Pauli operator $E$ on the physical space has \textit{weight} $t$ if it acts non-trivially on at most $t$ physical qudits.
Errors of weight $t$ are then spanned by Pauli operators acting on at most $t$ qudits. Due to linearity of quantum error correction, a code correcting $t$ Pauli errors can thus correct any weight-$t$ error.

\begin{definition}
    The distance $d \in \N$ of a code $\C$ is the smallest weight of an operator $F$ such that    \begin{equation}\label{eqn:code_distance}
        \bra{\psi}F\ket{\phi} = c(F) \braket{\psi|\phi},
    \end{equation}
    is violated by some codewords $\ket{\psi},\ket{\phi} \in \C$, where $c(F)$ is independent of $\ket{\psi},\ket{\phi}$.
\end{definition}

Since a code of distance $d$ satisfies \cref{eqn:code_distance} for all operators of weight at most $d-1$, the condition of \cref{thrm:Knill--Laflamme} holds for all errors of weight $\lfloor (d-1)/2 \rfloor$ or less. 

Besides Pauli noise, a particularly important type of errors in QEC are \textit{erasure errors}. A single-qudit erasure error maps a single-qudit state $\ket{\psi} \in \pazocal{H} = \Co^{\DP}$ to some state $\ket{s}$ that is orthogonal to the space spanned by the qudit's basis states, i.e.\ $\ket{s} \bot \, \pazocal{H}$. Then, by making a measurement to detect the presence of $\ket{s}$ we can determine whether an erasure error has occurred. A multi-qudit erasure error is a tensor product of single-qudit erasure errors on different qudits, with all local states $\ket{s_i}$ on different qudits mutually orthogonal. Then, by locally measuring on each qudit whether an erasure has occurred we are able to determine which qudits were erased, gaining classical information about the locations of the erasure errors. 

\begin{theorem}\label{thrm:QECC_corr_eras}
    A QECC with distance $d$ can correct $d-1$ erasure errors.
\end{theorem}
\begin{proof}
    See proof of Theorem 2.10 in \cite{gottesmansurviving}.
\end{proof}
Because any distance $d$ code can correct at least $\lfloor \frac{d-1}{2} \rfloor$ errors,
\cref{thrm:QECC_corr_eras} immediately implies an important equivalence:
\begin{corollary}\label{cor:2tErasure-tPauli_equiv}
    A QECC can correct arbitrary $t$-qudit errors if and only if it can correct $2t$ erasure errors.
\end{corollary}

Although erasure errors provide classical information about the location of the error, using PI codes to correct erasures does not require the use of this information because the code construction is permutation-invariant \cite{Ouyang_2021_deletions}. For PI codes, an erasure error is therefore equivalent to a \textit{deletion error}. Informally, a deletion error, also called qudit loss, is an erasure error that does not reveal classical information about the location of the erasure. For example, an erasure on the third qubit maps $1001 \mapsto 10s1$, while a deletion on the second or third qubit maps $1001 \mapsto 101$. Rigorously:
\begin{definition}
    A weight-$t$ deletion map $\Tr_I$ on an index set $I = \{i_1,i_2, \dots, i_t\}$ with $i_1<i_2< \dots < i_t$ is defined as a channel that traces out the systems at positions specified by $I$:
    \begin{equation}
        \Tr_I (\rho) = \Tr_{i_1} \circ \Tr_{i_2} \circ \dots \circ \Tr_{i_t} (\rho).
    \end{equation}
\end{definition}
We can now define the deletion channel:
\begin{definition}
    A $t$-deletion channel $\Del_t^n$ on $n$ systems is defined as a convex linear combination of all weight-$t$ deletion maps $\Tr_I$ with index sets of size $t$, i.e.\ with $|I|=t$:
    \begin{equation}
        \Del_t^n(\rho) = \sum_{I:|I|=t} p(I) \Tr_I(\rho),
    \end{equation}
    where $p(I)$ is a probability distribution.
\end{definition}
\noindent We say that $t$ deletion errors happened when a $t$-deletion channel acts on a state, and if a QECC can recover the state after a $t$-deletion channel, it can correct up to $t$ deletion errors.

\begin{theorem}[\cite{Ouyang_2021_deletions,aydin2024family}]\label{thrm:PI_deletion_equivalence}
    A PI QECC can correct arbitrary $t$-qudit errors if and only if it can correct up to $2t$ deletion errors.
\end{theorem}
\begin{proof}
Irrespective of the choice of the index set $I$ of size $t$, all weight-$t$ deletion maps $\Tr_I$ act identically on the states of the symmetric subspace, as these are invariant under permutations of the qudits. Thus, when restricting the deletion map to the symmetric subspace, all reduced states $\Tr_I(\rho)$ in the convex sum are equal. Therefore, $\Del_t^n(\rho)$ is equivalent to acting with $\Tr_I(\rho)$ on some fixed index set $I$ with $|I|=t$, so we can treat the general $t$-deletion channel as if we are deleting at known locations. This implies that when acting on PI codes deletion errors are equivalent to erasure errors.

As established earlier in \cref{cor:2tErasure-tPauli_equiv}, a QECC can correct arbitrary $t$-qudit errors iff it can correct up to $2t$ erasures. Because deletion and erasure errors are equivalent for PI codes, this concludes the proof.
\end{proof}
\begin{definition}
    If a PI code has blocklength $n$, logical dimension $\DL$, physical local dimension $\DP$ and distance at least $d$, we call it an $(n,\DL,\DP,d)$ code.
    This follows the definition from~\cite{aydin2025quantumerrorcorrectionsu2}.
\end{definition}

\subsection{Code lower bounds}
The scaling law of \cref{cor:optimal_scaling} relies on two lower bounds, which are optimal in different regimes.
Each of these bounds corresponds to specializing known lower bounds to the symmetric subspace.
First we state the Singleton bound.
This bound was first discovered independently by Knill and Laflamme~\cite{knill1997theory}, and Bennett, DiVincenzo, Smolin, and Wootters~\cite{bennett1996mixed}.
The bound was generalized to physical local dimension $\DP>2$ by Rains~\cite{rains1999nonbinary}.
\begin{theorem}[\cite{knill1997theory,bennett1996mixed,rains1999nonbinary}]
    Consider a quantum error-correcting code of blocklength $n$, logical dimension $\DL$, physical local dimension $\DP$, and code distance $d$.
    Then
    \begin{equation}
        K\leq\frac{\DP^{n-d+1}}{\DP^{d-1}}.
    \end{equation}
\end{theorem}
The reason we write the Singleton bound as this fraction, and not as $K\leq\DP^{n-2d+2}$, is to illustrate the correspondence with the symmetric Singleton bound from~\cref{thrm:sym_sing_bound} later.

Next, we also state the quantum Hamming bound
\begin{theorem}[\cite{ekert1996quantum}]
    Consider a quantum error-correcting code of blocklength $n$, logical dimension $\DL$, physical local dimension $\DP$.
    Assume the code corrects arbitrary weight $t$ errors, so that it has distance $d\geq 2t+1$.
    Additionally assume that the matrix $C$ from the Knill--Laflamme conditions in \cref{eq:Knill--Laflamme} has full rank.
    Then
    \begin{equation}
        \DL\sum_{j=0}^{t}\binom{n}{j}(\DP^2-1)^j\leq\DP^n.
    \end{equation}
\end{theorem}
Due to the quantum Hamming bound requiring the Knill--Laflamme matrix to have full rank, it is less universally applicable than the Singleton bound.
However, using the representation theory of the symmetric subspace we will be able to obtain a similar bound in~\cref{thrm:pack_bound} even when this matrix is singular.

\subsection{Representation theory prerequisites}
As the symmetric group and its representation theory play a central role in the arguments for the bounds, we review some of the facts we will use in our proofs.

\begin{definition}
    Let $V$ be a representation of some group $G$.
    Define the endomorphism representation $\End(V)$ as the set of matrices defined on $V$.
    The group $G$ acts on $\End(V)$ through conjugation:
    \begin{equation}
        (g,X)\mapsto gXg^{-1}.
    \end{equation}
\end{definition}
The special unitary group $\SU(\DP)$ acts on the symmetric subspace $\sym{n}{\DP}$ through $\ket{\psi} \mapsto U^{\otimes n}\ket{\psi}$.
Let $P_n$ be the projector on $\sym{n}{\DP}$.
As any PI code corresponds to a subspace $W\subseteq\sym{n}{\DP}$ of dimension $\DL$, it is uniquely defined by the projector $\Pi$ on $W$.
As this is a matrix, supported on the symmetric subspace, we can identify it with an element of $\End(\sym{n}{\DP})$.
Due to this correspondence, it is essential to understand the decomposition of the endomorphism representation for the symmetric subspace.

\begin{lemma}\label{lem:dec_of_end_rep}
    The endomorphism representation decomposes as
    \begin{equation}
        \End\left(\sym{n}{\DP}\right)\cong\bigoplus_{\ell=0}^n\mathcal{N}^{\DP}_{\ell,n}
    \end{equation}
    where $\mathcal{N}^{\DP}_{\ell,n}$ is the representation generated by letting $\SU(\DP)$ act on $P_n\left(\ket{0^{\otimes \ell}}\bra{1^{\otimes \ell}}\otimes I^{\otimes(n-\ell)}\right)P_n$.

    Equivalently, the irreps $\mathcal{N}^{\DP}_{\ell,n}$ are the representations of highest weight $(\ell,0,\dots,0,\ell)$ where there are $\DP-3$ zeroes when $\DP\geq3$, and the weight is $(2\ell)$ when $\DP=2$.
\end{lemma}
\begin{proof}
    Follows from standard representation theory, see e.g.\ Lemma~7 and Lemma~23 from~\cite{masanes2019measurement}.
\end{proof}
The irreps $\mathcal{N}^{\DP}_{\ell,n}$ are pairwise inequivalent and orthogonal with respect to the Hilbert--Schmidt inner product.
Therefore we can uniquely write any operator in the endomorphism representation as $A=\sum_{\ell=0}^nA_\ell$ with $A_\ell\in\mathcal{N}^{\DP}_{\ell,n}$.
We call $\ell$ the weight of $\mathcal{N}^{\DP}_{\ell,n}$, as it plays the role of the weight of a Pauli operator.
For qubits, $\mathcal{N}^{2}_{\ell,n}$ is the spin-$\ell$ representation, spanned by the spherical tensor operators of rank $\ell$.

\section{Casimir bound}\label{sec:casimir_bound}
Our first bound is based on the representation theory of the symmetric subspace.
It shows that the blocklength of a PI code grows at least quadratically with the number $t$ of deletions it corrects (\cref{cor:cas_bnd}).
Moreover, it reduces to an exact identity for the blocklength in terms of two remaining quantities which can be numerically evaluated (\cref{thrm:cas_bnd_exact}).
The argument rests on three ingredients:
\begin{enumerate}[label=(\roman*)]
    \item the operators on the symmetric subspace are graded by a weight $\ell$, the number of qudits they act on, and correcting $t$ deletions forces every traceless logical operator to have weight larger than $t$;
    \item the quadratic Casimir of $\SU(\DP)$ measures this weight quadratically, as it takes the value $\ell(\ell+\DP-1)$ on the operators of weight $\ell$;
    \item on a pure state of $n$ qudits, the same Casimir only grows linearly with $n$.
\end{enumerate}
Evaluating the Casimir on the codespace in these two ways forces $n(\DP-1)$ to be at least of the order of $(t+1)(t+\DP)$.
The first ingredient is a reformulation of the Knill--Laflamme conditions, which we use again for the packing bound (\cref{thrm:pack_bound}).
The Casimir is a tool to compare weights with the blocklength: in this section we define it and describe its primary purpose in this work, and we defer the computations and all the proofs to Appendix~\ref{app:casimir}.
In the following, we will always assume that $\DL,\DP\geq 2$ and $t\geq1$.

\subsection{Weights of operators on the symmetric subspace}

The next lemma justifies calling $\ell$ the weight of the irrep $\mathcal{N}^{\DP}_{\ell,n}$: the operators acting on $t$ qudits are exactly the operators of weight at most $t$.
\begin{lemma}\label{lem:im_of_iota}
    For $P_n$ the projector on $\sym{n}{\DP}$ and $X \in \End\left(\sym{t}{\DP}\right)$ a linear operator on the symmetric subspace, define the map $\iota_t^n:\End\left(\sym{t}{\DP}\right)\to\End\left(\sym{n}{\DP}\right)$ by setting \[\iota_t^n(X):=P_n\left(X\otimes I^{\otimes(n-t)}\right)P_n.\]
    Then the image of $\iota_t^n$ contains only the low-weight representations:
    \begin{equation}
        \im(\iota_t^n)=\bigoplus_{\ell=0}^t\mathcal{N}^{\DP}_{\ell,n}.
    \end{equation}
\end{lemma}
\begin{proof}
    See Appendix~\ref{app:cas_weights}.
\end{proof}
The map $\iota_t^n$ commutes with the action of $\SU(\DP)$, so by Schur's lemma it sends each irrep of $\End\left(\sym{t}{\DP}\right)$ to the irrep of the same weight.
It is moreover injective, as an operator on the symmetric subspace is determined by its expectation values on the states $\ket{\psi^{\otimes t}}$.

To utilize the representation-theoretic structure of PI codes, it is useful to restate the Knill--Laflamme conditions (\cref{thrm:Knill--Laflamme}) in a more operational form: no operator acting on $t$ qudits can distinguish the states of the code.
\begin{lemma}\label{lem:KL_operator_form}
    The subspace $W$ with projector $\Pi$ defines a PI code correcting $t$ deletions if and only if there exist constants $\lambda_X$ such that for all $X\in\End\left(\sym{t}{\DP}\right)$ it holds that
    \begin{equation}
        \Pi\iota_t^n(X)\Pi=\lambda_X\Pi.
    \end{equation}
\end{lemma}
\begin{proof}
    See Appendix~\ref{app:cas_weights}.
\end{proof}
Indeed, the products $E_x^\dagger E_y$ of the Kraus operators $E_x=\bra{x}\otimes I^{\otimes(n-t)}$ of $t$ deletions are the matrix elements $\ket{x}\bra{y}\otimes I^{\otimes(n-t)}$, which span the operators acting on $t$ qudits.

Combined with \cref{lem:im_of_iota}, the Knill--Laflamme conditions become a statement about weights.
\begin{lemma}[Weight gap]\label{lem:pauli_weight_gap}
    Let $W$ be a PI code correcting $t$ deletions and $\Pi$ a projector onto this codespace.
    Suppose $A$ is a traceless operator on the codespace $W$, that is, $\Pi A\Pi=A$ and $\Tr[A]=0$.
    Writing $A=\sum\limits_{\ell=0}^nA_\ell$ with $A_\ell\in\mathcal{N}^{\DP}_{\ell,n}$, we have that $A_\ell=0$ for all $\ell\leq t$.
\end{lemma}
\begin{proof}
    See Appendix~\ref{app:cas_weights}.
\end{proof}
Indeed, $\Tr[A\iota_t^n(X)]=\lambda_X\Tr[A]=0$ for every $X$, so $A$ is orthogonal to all the operators acting on $t$ qudits.
For PI codes this is the counterpart of the fact that a code of distance $d$ has no nontrivial logical operator of weight smaller than $d$.

\subsection{From the weight gap to the blocklength}
As is evident from \cref{lem:pauli_weight_gap}, a traceless operator on the codespace has no components of weight $\ell\leq t$, so that its smallest possible weight is $t+1$; in this sense we have a weight gap.
To translate this weight gap to a condition on the blocklength, we need a quantity which is sensitive to the weight and which can be evaluated on states.
This is the quadratic Casimir $C$ of $\SU(\DP)$ in the endomorphism representation.
\begin{definition}\label{def:casimir}
    Fix a real basis $\{T_i\}_{i=1}^{\DP^2-1}$ of Hermitian matrices for the traceless algebra on a single qudit $\mathfrak{sl}(\DP,\mathbb{C})$, normalized by $\Tr[T_iT_j]=\frac{\delta_{ij}}{2}$, and write $T_i^{(j)}:=I^{\otimes (j-1)}\otimes T_i\otimes I^{\otimes(n-j)}$.
    Let \[J_i:=\sum_{j=1}^nT_i^{(j)}\big|_{\sym{n}{\DP}}.\]
    Then for any linear operator $X$ supported on the symmetric subspace, the quadratic Casimir acts on $X$ by \[C(X):=\sum_{i=1}^{\DP^2-1}[J_i,[J_i,X]].\]
\end{definition}
It plays the role of a Laplacian on $\End\left(\sym{n}{\DP}\right)$; for qubits it is the squared total angular momentum.
As $C$ commutes with the action of $\SU(\DP)$, by Schur's lemma it acts on each irrep as a scalar, and this scalar is quadratic in the weight (\cref{lem:cas_eig_vals}):
\begin{equation}\label{eq:cas_eig_vals}
    C|_{\mathcal{N}^{\DP}_{\ell,n}}=\ell(\ell+\DP-1).
\end{equation}
We evaluate the Casimir on an operator $A$ through its \textit{Dirichlet energy} $\mathcal{E}(A):=\langle A,C(A)\rangle_\ast$, where the \textit{star inner product} $\langle\cdot,\cdot\rangle_\ast$ is a suitable $\SU(\DP)$-invariant inner product on $\End\left(\sym{n}{\DP}\right)$ with norm $\lVert\cdot\rVert_\ast$ (see \cref{def:star_inner_product,def:dirichlet_energy}).
By orthogonality of the irreps,
\begin{equation}\label{eq:energy_weights}
    \mathcal{E}(A)=\sum_{\ell=0}^n\ell(\ell+\DP-1)\lVert A_\ell\rVert_\ast^2,
\end{equation}
so that $\mathcal{E}(A)/\lVert A\rVert_\ast^2$ is the average of the Casimir over the weights of $A$.
The bound follows by computing this average in two ways.

\subsubsection*{Logical operators have large energy}
By the weight gap (\cref{lem:pauli_weight_gap}), a traceless operator $A$ on the codespace only has weights $\ell\geq t+1$, on which the Casimir is at least $(t+1)(t+\DP)$.
Therefore (\cref{lem:pauli_bound})
\begin{equation}\label{eq:energy_gap}
    \mathcal{E}(A)=(t+1)(t+\DP)\lVert A\rVert_\ast^2+H(A),\qquad H(A)\geq0,
\end{equation}
where the \textit{Pauli residual} $H(A)$ (\cref{def:pauli_residual}) collects the contributions of the weights $\ell>t+1$.
It vanishes if and only if $A\in\mathcal{N}^{\DP}_{t+1,n}$.

\subsubsection*{Pure states have small energy}
The star inner product is chosen such that the energy of a pure state is fixed by the blocklength and physical local dimension.
For every state $\ket{\psi}\in\sym{n}{\DP}$ with $\rho_\psi=\ket{\psi}\bra{\psi}$, we have (\cref{lem:pure_state_bound})
\begin{equation}\label{eq:energy_pure}
    \mathcal{E}(\rho_\psi)=\frac{n(\DP-1)}{2}\lVert \rho_\psi\rVert_\ast^2.
\end{equation}
This is linear in $n$, while the Casimir itself reaches $n(n+\DP-1)$, therefore a pure state of $n$ qudits cannot be concentrated on large weights.

\subsubsection*{Combining the two}
The identities \eqref{eq:energy_gap} and \eqref{eq:energy_pure} are not directly compatible due to the first holding only for traceless operators, and the other only for rank 1 projectors.
To bridge the gap between them, we split a pure state $\ket{\psi}\in W$ as $\rho_\psi=\frac{\Pi}{\DL}+A_\psi$, where $A_\psi$ is traceless and supported on the codespace, and we use Haar-averages over the set of pure states of $W$.
Expanding the Dirichlet energy of this sum gives
\begin{equation}
    \mathcal{E}(\rho_\psi)=\mathcal{E}(A_\psi)+\mathcal{E}\left(\frac{\Pi}{\DL}\right)+\left\langle A_\psi,C\left(\frac{\Pi}{\DL}\right)\right\rangle_\ast+\left\langle\frac{\Pi}{\DL},C(A_\psi)\right\rangle_\ast.
\end{equation}
The last two terms are linear in $A_\psi$, so they average to zero as $\mathbb{E}_\psi[A_\psi]=0$, and \eqref{eq:energy_pure} becomes
\begin{equation}\label{eq:energy_split}
    \frac{n(\DP-1)}{2}\mathbb{E}_\psi\left[\lVert \rho_\psi\rVert_\ast^2\right]=\mathbb{E}_\psi\left[\mathcal{E}(A_\psi)\right]+\mathcal{E}\left(\frac{\Pi}{\DL}\right).
\end{equation}
The first term on the right hand side is given by \eqref{eq:energy_gap}, and the norms of $A_\psi$ and $\rho_\psi$ are related by the second moment of the Haar measure, $\mathbb{E}_\psi\left[\lVert A_\psi\rVert_\ast^2\right]=\frac{\DL-1}{2\DL}\mathbb{E}_\psi\left[\lVert\rho_\psi\rVert_\ast^2\right]$ (\cref{lem:avg_zero_trace}).
Solving for $n$ we obtain the main result of this section.

\begin{theorem}\label{thrm:cas_bnd_exact}
    Consider a PI code $W\subset\sym{n}{\DP}$ with logical dimension $\DL$ correcting $t$ deletions, with codespace projector $\Pi$.
    For a pure state $\ket{\psi}$ in $W$ write $\rho_\psi=\ket\psi\bra\psi$ and $A_\psi=\rho_\psi-\frac{\Pi}{\DL}$.
    Define the two residual quantities
    \begin{align}
        H_\Pi&:=\frac{\DL+1}{\DL(\DP-1)}\frac{\mathbb{E}_\psi\left[H(A_\psi)\right]}{\left\lVert\frac{\Pi}{\DL}\right\rVert_\ast^2},\\
        \mathcal{E}_\Pi&:=\frac{\DL+1}{\DL(\DP-1)}\frac{\mathcal{E}\left(\frac{\Pi}{\DL}\right)}{\left\lVert\frac{\Pi}{\DL}\right\rVert_\ast^2}.
    \end{align}
    Then the blocklength satisfies
    \begin{equation}
        n=\frac{(\DL-1)(t+1)(t+\DP)}{\DL(\DP-1)}+H_\Pi+\mathcal{E}_\Pi.
    \end{equation}
    Additionally, $H_\Pi\geq0$ and $\mathcal{E}_\Pi>0$.
\end{theorem}
\begin{proof}
    See Appendix~\ref{app:cas_proof}.
\end{proof}
The first term comes from the weight gap alone.
The residual $H_\Pi$ measures how far the traceless logical operators extend above the smallest allowed weight $t+1$, while $\mathcal{E}_\Pi$ is the energy of the maximally mixed state on the codespace, which would vanish only for $\Pi=P_n$.
Both are explicit in $\Pi$ and can be numerically evaluated for a given code.
Dropping them yields the bound.

\begin{corollary}[Casimir bound]\label{cor:cas_bnd}
    For a PI code with logical and physical dimension $\DL,\DP$ respectively correcting $t$ deletions, the blocklength $n$ satisfies
    \begin{equation}
        n>\frac{(\DL-1)(t+1)(t+\DP)}{\DL(\DP-1)}.
    \end{equation}
\end{corollary}
In particular $n>\frac{t^2}{2(\DP-1)}$ for every $\DL\geq2$, so the blocklength is at least quadratic in the number of deletions.

\section{Packing bound}\label{sec:packing_bound}
From the Casimir bound (\cref{cor:cas_bnd}) we can already see that the blocklength is generally quadratic in the number of deletions.
To obtain a blocklength linear in the code distance, the Casimir bound tells us that we generally need the physical local dimension $\DP$ to grow linearly in the weight of correctable deletions $t$.
However, the dependence of this bound is very poor in terms of the logical dimension $\DL$.
One would expect that a larger $\DP$ would allow a more efficient encoding of the $\DL$ logical states, so that the scaling of the lower bounds depends on the parameters $\DL,\DP$ in a nonseparable manner.

The essential idea behind the lower bound is to develop a Hamming-like bound~\cite{gottesman1997stabilizercodesquantumerror} for the symmetric subspace.
Suppose we have a PI code with logical basis states $\ket{i_L}$, and we are able to correct for arbitrary weight $u$ errors.
The idea is then, that for any two such errors $E_a,E_b$, the vectors $E_a\ket{i_L}$ and $E_b\ket{j_L}$ are orthogonal whenever $i\neq j$.
Pick a basis $\{E_a\}_{a=1}^M$ of the set of correctable errors.
We then obtain $\DL$ different subspaces, given by $V_i=\spn\{E_a\ket{i_L}\}_{a=1}^M$, which are all mutually orthogonal.
If for a given $i$, the vectors $E_a\ket{i_L}$ were all linearly independent, we would immediately be able to conclude $M\DL \leq D_{\DP}(n)$, where $M$ is the size of the error basis and $D_{\DP}(n)$ denotes the dimension of $\sym{n}{\DP}$.
However, generally such error vectors will not be linearly independent.
Instead, we consider the operators $E_a\ket{i_L}\bra{i_L}E_a^\dagger$.
Summing over $a$, we obtain an operator $\rho_i$ whose image is exactly $V_i$.
Moreover, $\Tr\left[\rho_i^2\right]$ contains exactly the overlap terms of the form $\lvert\bra{i_L}E_a^\dagger E_b\ket{i_L}\rvert^2$.
By analyzing the superoperator $X\mapsto\sum_a E_aXE_a^\dagger$ and its eigenvalues, we are able to probe information about the dimensions of the $V_i$.
This allows us to derive a different lower bound, which is much stronger than the Singleton bound in certain parameter regimes.

The argument rests on three ingredients:
\begin{enumerate}[label=(\roman*)]
    \item the deleted qudits carry no information about the encoded state, which yields a Singleton bound adapted to the symmetric subspace;
    \item the errors acting on $u$ qudits map the logical basis states to mutually orthogonal subspaces, which yields the packing bound $\DL M\leq\frac{D_{\DP}(n)}{b^2}$ with $M=D_{\DP}(u)^2$, where $b$ is a lower bound on the normalized eigenvalues of the superoperator above on the operators of weight at most $2u$;
    \item these eigenvalues are polynomials in the values $\ell(\ell+\DP-1)$ of the Casimir which behave as a damped harmonic oscillator, and they are bounded from below as soon as the blocklength is as large as the Casimir bound requires.
\end{enumerate}
Choosing $u$ proportional to $t$, the last two ingredients force $n$ to be at least of the order of $\frac{t^2}{\DP-1}\DL^{1/(\DP-1)}$.
Together with the first ingredient, this gives a lower bound on the minimal blocklength which is optimal up to a constant in all the parameters (\cref{ch:upper_bound}). In the following subsections we go in more detail behind each of the steps. All the proofs are deferred to Appendix~\ref{app:packing}.

\subsection{The symmetric Singleton bound}
First we consider a Singleton bound, adapted to the symmetric subspace.
\begin{definition}
    We write $D_{\DP}(r):=\binom{r+\DP-1}{\DP-1}$ for the dimension of the symmetric subspace $\sym{r}{\DP}$.
\end{definition}

To derive the symmetric Singleton bound, we first use the complementary channel version of the Knill--Laflamme conditions~\cite{beny2010general}.
\begin{lemma}\label{lem:const_traced_sys}
    Pick a basis for the codespace by choosing an isometry $V:\mathbb{C}^{\DL}\to W$.
    Then the PI code $W$ corrects $t$ deletions iff there is some state $\sigma$ on $t$ qudits such that for all states $\rho$ on $\mathbb{C}^{\DL}$ it holds that
    \begin{equation}
        \Tr_{n-t}[V\rho V^\dagger]=\sigma,
    \end{equation}
    where $\Tr_{n-t}$ is the partial trace over $n-t$ of the qudits.
\end{lemma}
\begin{proof}
    See Appendix~\ref{app:pack_singleton}.
\end{proof}

The following bound also previously appeared as Proposition~26 in a preprint by Kreindel and Zabokritskiy~\cite{kreindel2026bosoniclosscodesbounded}.
\begin{theorem}[Symmetric Singleton bound]\label{thrm:sym_sing_bound}
    For a PI code correcting $t$ deletions with blocklength $n$, it holds that
    \begin{equation}
        \DL D_{\DP}(t)\leq D_{\DP}(n-t).
    \end{equation}
\end{theorem}
\begin{proof}
    See Appendix~\ref{app:pack_singleton}.
\end{proof}
In a nutshell: the proof compares the $t$ deleted qudits with the $n-t$ remaining ones for the maximally mixed state on the codespace.
By \cref{lem:const_traced_sys} the deleted qudits are decoupled from the logical information, so the remaining qudits have to carry an entropy of $\log\DL$ on top of the entropy of the deleted ones, while they are confined to $\sym{n-t}{\DP}$.
The theorem is the usual Singleton bound $\DL\DP^{t}\leq\DP^{n-t}$ with the dimensions of the full spaces replaced by those of the symmetric subspaces.

Taking $\DP=2$, the symmetric subspace dimension is $D_2(n)=n+1$.
A PI code of distance $d$ can correct for $d-1$ deletions.
This yields a bound of $n\geq d(\DL+1)-2$.
For $\DL=2$, this scales as $3d$ rather than the usual $2d$ scaling for the Singleton bound.

\subsection{The packing bound}
The vector spaces spanned by operators acting on at most $i$ qudits at a time provide a natural filtration of $\End\left(\sym{n}{\DP}\right)$, or equivalently so do the images of the $\iota_i^n$ from \cref{lem:im_of_iota}.
As these spaces correspond exactly to the errors we want our codes to correct, we introduce notation for them.
\begin{definition}
    We define the space of $i$-local operators as
    \begin{equation}
        \mathcal{A}^n_i:=\im\ \iota_i^n=\bigoplus_{\ell=0}^i\mathcal{N}^{\DP}_{\ell,n}.
    \end{equation}
\end{definition}
As $\iota_i^n$ is injective, $\mathcal{A}^n_i$ has dimension $D_{\DP}(i)^2$.
The product of an $i$-local and a $j$-local operator is $(i+j)$-local, that is, $\mathcal{A}^n_i\mathcal{A}^n_j\subseteq\mathcal{A}^n_{i+j}$ (\cref{app:filt_err_alg}).
Detecting an error $F$ requires $\Pi F\Pi=c(F)\Pi$ as in \eqref{eqn:code_distance}, with the single operator $F$ between the projectors, whereas correcting a set of errors requires $\Pi E_a^\dagger E_b\Pi=C_{ab}\Pi$ for the products of any two of them (\cref{thrm:Knill--Laflamme}), and these products are less local than the errors themselves.
Treating $E_a^\dagger E_b$ as $F$ in the detection criterion, this is why a code correcting the errors in $\mathcal{A}^n_u$ has to detect those in $\mathcal{A}^n_{2u}$.

Using the subspaces $\mathcal{A}_i^n$, we can define the packing operators which play the central role in our packing bound.
\begin{definition}\label{def:packing_operator}
Choose a Hilbert--Schmidt orthonormal basis $\{B_i\}_{i=1}^{D_{\DP}(j)^2}$ of $\mathcal{A}_j^n$.
For simplicity we have omitted the blocklength $n$ and the index $j$ from the basis elements.
Define the packing operator $\Phi_j$ on $\End\left(\sym{n}{\DP}\right)$ as
\begin{equation}
    \Phi_j(X):=\frac{D_{\DP}(n)}{D_{\DP}(j)^2}\sum_{i}B_iXB_i^\dagger,
\end{equation}
where the prefactor is chosen such that $\Phi_j(P_n)=P_n$.
\end{definition}
The packing operator is the normalized version of the superoperator $X\mapsto\sum_aE_aXE_a^\dagger$ mentioned in the beginning of this \cref{sec:packing_bound} above, for the errors acting on $j$ qudits.

\begin{lemma}\label{lem:pack_op_equi}
    The packing operator $\Phi_u$ is independent of the chosen basis, and $\SU(\DP)$ equivariant.
\end{lemma}
\begin{proof}
    See Appendix~\ref{app:pack_bound}.
\end{proof}

By \cref{lem:pack_op_equi} and Schur's lemma, the packing operator must act on each of the spaces $\mathcal{N}^{\DP}_{\ell,n}$ as a scalar.
By bounding these scalars, we can obtain a bound which is stronger than the symmetric Singleton bound in certain parameter regimes, and which we call the packing bound.
The following theorem is obtained by studying the Hilbert--Schmidt norm of $\Phi_u\left(\frac{\Pi}{\DL}\right)$.

\begin{theorem}[Packing bound]\label{thrm:pack_bound}
    Suppose $\Pi$ is the codespace projector of an $(n,\DL,\DP,2t+1)$ PI code, that is, of a PI code correcting $2t$ deletions.
    Suppose that the eigenvalues of $\Phi_{u}$ on $\mathcal{A}^n_{2u}$ are bounded from below in absolute value by some $b>0$, where $u\leq t$.
    Then
    \begin{equation}
        \DL D_{\DP}(u)^2\leq \frac{D_{\DP}(n)}{b^2}.
    \end{equation}
\end{theorem}
\begin{proof}
    See Appendix~\ref{app:pack_bound}.
\end{proof}
For $b=1$ this is the ideal packing bound $M\DL\leq D_{\DP}(n)$ for the $M=D_{\DP}(u)^2$ errors acting on $u$ qudits, and in general $b$ is the price for the possible linear dependence of the error vectors.
The proof estimates the norm of $\Phi_u\left(\frac{\Pi}{\DL}\right)=\frac{1}{\DL}\sum_i\rho_i$ in two ways, where now $\rho_i:=\Phi_u\left(\ket{i_L}\bra{i_L}\right)$.
On the one hand, the $\rho_i$ have mutually orthogonal supports $V_i$, and their norms are sums of the overlaps $\lvert\bra{i_L}B_\alpha^\dagger B_\beta\ket{i_L}\rvert^2$.
As $B_\alpha^\dagger B_\beta\in\mathcal{A}^n_{2u}$, by the Knill--Laflamme conditions these overlaps do not depend on $i$ and only involve the part of $\Pi$ of weight at most $2u$, and Bessel's inequality bounds their sum from above.
On the other hand, $\Phi_u$ shrinks this part of $\Pi$ at most by the factor $b$.

\subsection{The eigenvalues of the packing operator} This subsection is dedicated to lower bounding the eigenvalues of $\Phi_u$, so finding a lower bound expression for $b$ from \cref{thrm:pack_bound}.
The eigenvalues of $\Phi_u$ can be computed using the MacWilliams transform machinery for PI codes developed by Kubischta and Teixeira~\cite{kubischta2026macwilliams,teixeira2026orthogonal}.
As $\mathcal{A}_{u}^n=\bigoplus_{\ell=0}^u\mathcal{N}^{\DP}_{\ell,n}$, we can pick Hilbert--Schmidt orthonormal bases $\{B^\ell_i\}_i$ for the spaces $\mathcal{N}^{\DP}_{\ell,n}$, and then $\bigcup_{\ell\leq u} \{B^\ell_i\}_i$ forms a basis for $\mathcal A^n_u$.
Substituting this into the formula for $\Phi_u$, we see that
\begin{equation}\label{eq:pack_op_twirls}
    \Phi_u(X)=\frac{D_{\DP}(n)}{D_{\DP}(u)^2}\sum_{\ell=0}^u\mathcal T_\ell(X),\qquad\mathcal{T}_\ell(X):=\sum_iB^\ell_iX\left(B^\ell_i\right)^\dagger,
\end{equation}
where the $\mathcal T_\ell$ are the usual twirl operators.
\begin{lemma}\label{lem:evs_of_packing_op}
    Let $\lambda_\ell=\ell(\ell+\DP-1)$ be the eigenvalues \eqref{eq:cas_eig_vals} of the quadratic Casimir.
    Then the scalar by which $\Phi_u$ acts on $\mathcal{N}^{\DP}_{\ell,n}$ is $Q_u(\lambda_\ell)$.
    Here $Q_u$ is a polynomial of degree $u$ defined by $Q_{-1}=0$, $Q_0=1$, and for $0\leq j<n$
    \begin{equation}\label{eq:q_recur_relation}
        Q_{j+1}(x)=\left(1-\frac{x}{a_j}\right)Q_j(x)+\frac{c_j}{a_j}(Q_j(x)-Q_{j-1}(x)).
    \end{equation}
    Here the $a_j,c_j$ are constants defined through
    \begin{equation}\label{eq:ac_equation}
        a_j:=\frac{(n-j)(n+j+\DP)(j+\DP)^2}{(2j+\DP)(2j+\DP+1)},\qquad
        c_j:=\frac{(n-j)(n+j+\DP)j^2}{(2j+\DP)(2j+\DP-1)}.
    \end{equation}
\end{lemma}
\begin{proof}
    See Appendix~\ref{app:pack_evs}.
\end{proof}
The eigenvalues of the packing operator thus depend on the weight only through the Casimir.
For instance $Q_u(\lambda_0)=Q_u(0)=1$ for all $u$, in accordance with $\Phi_u(P_n)=P_n$, and $Q_1(x)=1-\frac{(\DP+1)x}{\DP n(n+\DP)}$.
Smoothly interpolating the $j$ in the recurrence relation and Taylor expanding, the interpolated $Q_j(x)$ can be shown to obey the equation of motion for a damped harmonic oscillator, with $j$ the variable for position and $x$ the variable for time.
For large $\ell$, the $Q_u(\lambda_\ell)$ can be expected to be small, while initially in the undamped phase they are expected to be large.

The following corollary makes this precise for the weights $\ell\leq2u$ which enter the packing bound.
Its assumption on $n$ is exactly what the Casimir bound provides: a large blocklength makes the oscillator slow.
\begin{corollary}\label{cor:twirl_evs_lb}
    Set $u=\left\lfloor\frac{t}{8}\right\rfloor$.
    Suppose that $\DP-1\leq u$ and $n\geq\frac{t^2}{2(\DP-1)}$.
    Then
    \begin{equation}
        Q_u(\lambda_\ell)\geq e^{-(\DP-1)/2},\quad 0\leq\ell\leq 2u.
    \end{equation}
\end{corollary}
\begin{proof}
    See Appendix~\ref{app:pack_evs}.
\end{proof}

\subsection{The lower bound on the blocklength}
We can now combine the three bounds.
For $\DP-1\leq\frac{t}{8}$, the Casimir bound (\cref{cor:cas_bnd}) guarantees the assumption of \cref{cor:twirl_evs_lb}, and the packing bound with $b=e^{-(\DP-1)/2}$ gives $\DL D_{\DP}(u)^2\leq e^{\DP-1}D_{\DP}(n)$ for $u=\left\lfloor\frac{t}{8}\right\rfloor$.
As $D_{\DP}(r)$ is of the order of $\frac{r^{\DP-1}}{(\DP-1)!}$, this forces $n$ to be at least of the order of $\frac{u^2}{\DP-1}\DL^{1/(\DP-1)}$.
For larger $\DP$ the symmetric Singleton bound suffices.
\begin{theorem}\label{thrm:almost_optimal_scaling}
    For any PI code with parameters $(n,\DL,\DP,t+1)$, it holds that
    \begin{equation}
        n\geq\frac{1}{128e}\frac{t^2}{\DP-1}\DL^{1/(\DP-1)}.
    \end{equation}
\end{theorem}
\begin{proof}
    See Appendix~\ref{app:pack_scaling}.
\end{proof}
Compared to the Casimir bound, the quadratic scaling in $t$ now comes with the factor $\DL^{1/(\DP-1)}$, which couples the logical and the physical dimension.

Depending on the scalings of the parameters $\DP,\DL,t$, the bound from \cref{thrm:almost_optimal_scaling} might no longer be optimal.
To give a concrete example, consider the code construction in~\cite[Theorem VII.8]{aydin2025quantumerrorcorrectionsu2}.
There the authors show that for any set of parameters satisfying
$\DP=n,\DL=o\left(2^n\right), t=o\left(\frac{n}{\log n}\right)$, there exists a sequence of PI codes with parameters $(n,\DL,n,t+1)$.
Choosing $\DL=2^{n/2}$ and $t=\sqrt{n}$, their construction yields a family of PI codes whose parameters scale as $n=\Theta(t^2)$.
However, substituting these parameter choices in the lower bound of \cref{thrm:almost_optimal_scaling}, we find it yields $n=\Omega(1)$.
For this particular parameter regime, the symmetric Singleton bound instead provides the correct scaling.
For the universal scaling law, we package these two bounds into a single quantity.

\begin{definition}
    We define the symmetric Singleton length $S_{\DP}(\DL,t)$ as
    \begin{equation}
        S_{\DP}(\DL,t):=t+\min\{r\in\mathbb{N}\mid D_{\DP}(r)\geq\DL D_{\DP}(t)\}.
    \end{equation}
\end{definition}
It is the smallest blocklength allowed by the symmetric Singleton bound: by \cref{thrm:sym_sing_bound} every $(n,\DL,\DP,t+1)$ PI code satisfies $n\geq S_{\DP}(\DL,t)$.
We write $n_{\min}(\DL,\DP,t)$ for the minimum blocklength of a PI code with logical dimension $\DL$ and physical local dimension $\DP$ correcting $t$ deletions.

Finally, we state the full lower bound.
\begin{theorem}\label{thrm:optimal_lower_bound}
    The minimum blocklength for PI codes $n_{\min}(\DL,\DP,t)$ satisfies
    \begin{equation}
        n_{\min}(\DL,\DP,t)\geq\frac{1}{2(1+128e)}\left(1+\frac{t}{\DP-1}\right)S_{\DP}(\DL,t).
    \end{equation}
    In particular
    \begin{equation}
        n_{\min}(\DL,\DP,t)=\Omega\left(\left(1+\frac{t}{\DP-1}\right)S_{\DP}(\DL,t)\right).
    \end{equation}
\end{theorem}

\begin{proof}
    See Appendix~\ref{app:pack_scaling}.
\end{proof}
When $q=\mathcal O(t)$ the symmetric Singleton length is comparable to $t\DL^{1/(\DP-1)}$, as
\begin{equation}\label{eq:S_bounds}
    t+t\DL^{1/(\DP-1)}\leq S_{\DP}(\DL,t)\leq t+(t+\DP-1)\DL^{1/(\DP-1)}.
\end{equation}
The theorem follows as $\left(1+\frac{t}{\DP-1}\right)S_{\DP}(\DL,t)$ is therefore at most twice the sum of the two lower bounds $S_{\DP}(\DL,t)$ and $\frac{t^2}{\DP-1}\DL^{1/(\DP-1)}$.

\section{Matching upper bound}\label{ch:upper_bound}
In this section, we show there exist families of codes whose parameters match the scaling of \cref{thrm:optimal_lower_bound}.
We use the framework of $\ell^1$ codes of Aydin, Albert and Barg~\cite{aydin2025quantumerrorcorrectionsu2}.
Rather than giving an explicit construction matching the lower bound, we give a counting argument from which we can prove the codes exist.

Write $\mathcal{S}_{\DP,n}=\{\lambda\mid\lambda\partition{\DP}n\}$ for the set of compositions $\lambda=(\lambda_0,\dots,\lambda_{\DP-1})$ of $n$ into $\DP$ non-negative parts, so that $\lvert\mathcal{S}_{\DP,n}\rvert=D_{\DP}(n)$.
They label the standard basis of $\sym{n}{\DP}$: the basis state labelled by $\lambda$ is the uniform superposition of the computational basis states with $\lambda_i$ qudits in the state $\ket{i}$.
We equip it with the distance $d(\mu,\nu):=\frac{1}{2}\lVert\mu-\nu\rVert_1$, and call a subset $\mathcal{C}\subseteq\mathcal{S}_{\DP,n}$ an $\ell^1$ code of distance $d$ if $d(\mu,\nu)\geq d$ for all distinct $\mu,\nu\in\mathcal{C}$.
By~\cite[Theorem VII.5]{aydin2025quantumerrorcorrectionsu2}, an $(n,\DL,\DP,t+1)$ PI code exists as soon as there is an $\ell^1$ code $\mathcal C\subseteq\mathcal{S}_{\DP,n}$ of distance $t+1$ with
\begin{equation}\label{eq:AAB_size}
    \lvert \mathcal C\rvert\geq(\DL-1)D_{\DP}(t)+1.
\end{equation}
It therefore suffices to show that such a $\mathcal{C}$ exists for $n=c\left(1+\frac{t}{\DP-1}\right)S_{\DP}(\DL,t)$ with $c$ a constant.
By providing a lower bound on the maximum size of an $\ell^1$ code of distance $t+1$, we are able to prove that this is the case for the constant $c=16$.
The lower bound is obtained by a greedy argument: the codewords are chosen one by one, each outside the balls of radius $t$ around the previous codewords, which is possible as long as these balls do not cover $\mathcal{S}_{\DP,n}$.
A similar counting argument, which uses the average instead of the largest size of the balls, appears in~\cite[Corollaries 17 and 18]{kreindel2026bosoniclosscodesbounded}, where it gives a lower bound on the logical dimension at a given blocklength.

\begin{definition}
    Let $V(t,\DP,n)$ be the size of the largest ball with radius $t$ in $\mathcal{S}_{\DP, n}$, where the ball with radius $t$ centered on $\lambda$ is $B(\lambda,t):=\{\mu\in\mathcal{S}_{\DP,n}\mid d(\lambda,\mu)\leq t\}$.
\end{definition}

\begin{lemma}\label{lem:code_bound_by_sphere}
    Let $\mathcal C\subseteq\mathcal{S}_{\DP,n}$ be the largest $\ell^1$ code of distance greater than $t$. Then
    \begin{equation}
        \lvert\mathcal C\rvert\geq\frac{D_{\DP}(n)}{V(t,\DP,n)}.
    \end{equation}
\end{lemma}
\begin{proof}
    See Appendix~\ref{app:upper}.
\end{proof}

Before proving the upper bound, we first give two estimates for $V$, which will be useful for the two regimes $t\leq\DP-1$ and $t>\DP-1$ respectively.
\begin{lemma}\label{lem:max_sphere_size}
    Let $V(t,\DP,n)$ be the size of the largest ball with radius $t$ in $\mathcal{S}_{\DP, n}$.
    Then the following two bounds hold:
    \begin{align}
        V(t,\DP,n)&\leq D_{\DP}(t)^2,\\
        V(t,\DP,n)&\leq 2^{\DP-1}D_{\DP}(2t)\leq\left(4e\left(1+\frac{t}{\DP-1}\right)\right)^{\DP-1}.
    \end{align}
\end{lemma}
\begin{proof}
    See Appendix~\ref{app:upper}.
\end{proof}

\begin{lemma}\label{lem:AAB_estimate}
    Let
    \begin{equation}
        n=\left\lfloor16\left(1+\frac{t}{\DP-1}\right)S_{\DP}(\DL,t)\right\rfloor.
    \end{equation}
     Then
     \begin{equation}
         \frac{D_{\DP}(n)}{D_{\DP}(S_{\DP}(\DL,t)-t)}\geq\begin{cases}
             D_{\DP}(t)^2,\quad &t\leq \DP-1\\
             2^{\DP-1}D_{\DP}(2t),\quad &t>\DP-1
         \end{cases}.
     \end{equation}
\end{lemma}
\begin{proof}
    See Appendix~\ref{app:upper}.
\end{proof}

\begin{theorem}\label{thrm:optimal_upper_bound}
    The PI code minimal blocklength satisfies
    \begin{equation}
        n_{\min}(\DL,\DP,t)\leq16\left(1+\frac{t}{\DP-1}\right)S_{\DP}(\DL,t).
    \end{equation}
\end{theorem}
\begin{proof}
    Let $n$ be as in \cref{lem:AAB_estimate}.
    In each of the two regimes, \cref{lem:max_sphere_size,lem:AAB_estimate} together imply that
    \begin{equation}
        \frac{D_{\DP}(n)}{V(t,\DP,n)}\geq D_{\DP}(S_{\DP}(\DL,t)-t)\geq \DL D_{\DP}(t)\geq (\DL-1)D_{\DP}(t)+1.
    \end{equation}
    The second inequality follows from the definition of the symmetric Singleton length.
    By \cref{lem:code_bound_by_sphere} there is an $\ell^1$ code of distance $t+1$ in $\mathcal{S}_{\DP,n}$ satisfying \eqref{eq:AAB_size}.
    Finally, using~\cite[Theorem VII.5]{aydin2025quantumerrorcorrectionsu2}, we conclude there exists a PI code with parameters $(n,\DL,\DP,t+1)$.
\end{proof}

\begin{corollary}\label{cor:optimal_scaling}
    The minimum blocklength for a PI code with parameters $(n,\DL,\DP,t+1)$ satisfies
    \begin{equation}
        n_{\min}(\DL,\DP,t)=\Theta\left(\left(1+\frac{t}{\DP-1}\right)S_{\DP}(\DL,t)\right).
    \end{equation}
\end{corollary}
\begin{proof}
    The lower bound follows from \cref{thrm:optimal_lower_bound}, while the upper bound follows from \cref{thrm:optimal_upper_bound}.
\end{proof}
A perhaps surprising consequence of the proof of the upper bound, is that the $\ell^1$ code construction from Aydin, Albert and Barg~\cite{aydin2025quantumerrorcorrectionsu2} already can attain the optimal scaling.
Therefore, codes which are not obtained from $\ell^1$ codes can only be advantageous for improving the constant beyond their construction.

\section{Discussion}\label{sec:discussion}
In this work, we analyzed lower bounds for the blocklength of PI codes, and proved how the minimal blocklength of a PI code scales in terms of its parameters.
The Casimir bound (\cref{cor:cas_bnd}) is an explicit bound which follows from an exact identity for the blocklength, the packing bound (\cref{thrm:almost_optimal_scaling}) adds the dependence on the logical dimension, and together with the codes of \cref{ch:upper_bound} they determine the minimal blocklength up to a universal constant (\cref{cor:optimal_scaling}).
We now discuss what these results imply.

\subsection{The two regimes of the scaling law}
The scaling law of \cref{cor:optimal_scaling} behaves differently depending on whether the number of deletions is small or large compared to the local dimension.

For $t\leq\DP-1$ the prefactor $1+\frac{t}{\DP-1}$ is at most $2$, and \cref{thrm:sym_sing_bound,thrm:optimal_upper_bound} give
\begin{equation}
    S_{\DP}(\DL,t)\leq n_{\min}(\DL,\DP,t)\leq32\,S_{\DP}(\DL,t),\qquad t\leq\DP-1.
\end{equation}
In this regime the symmetric Singleton bound is attained up to a constant factor.
The only cost of permutation invariance is then the replacement of the dimensions $\DP^r$ in the usual Singleton bound by the dimensions $D_{\DP}(r)$ of the symmetric subspaces.

For $t\geq\DP-1$ the symmetric Singleton length satisfies $S_{\DP}(\DL,t)\leq3t\DL^{1/(\DP-1)}$ by \eqref{eq:S_bounds}, and \cref{thrm:almost_optimal_scaling,thrm:optimal_upper_bound} give
\begin{equation}\label{eq:quadratic_regime}
    \frac{1}{128e}\frac{t^2}{\DP-1}\DL^{1/(\DP-1)}\leq n_{\min}(\DL,\DP,t)\leq96\frac{t^2}{\DP-1}\DL^{1/(\DP-1)},\qquad t\geq\DP-1.
\end{equation}
In particular, for a fixed local dimension the minimal blocklength of a PI code is quadratic in the number of deletions, $n_{\min}=\Theta\left(t^2\DL^{1/(\DP-1)}\right)$.
For qubits this reads $n_{\min}=\Theta\left(t^2\DL\right)$, which is the scaling of the codes of Ouyang~\cite{ouyang2017permutation}, whose blocklength is $(t+1)^2(\DL-1)$ for even $t$.
For larger $\DP$ the blocklength of these codes does not change, while the optimal dependence on the logical dimension improves to $\DL^{1/(\DP-1)}$.

This is in sharp contrast with quantum codes without codespace symmetries.
There the blocklength only has to be linear in $t$: the quantum Singleton bound reads $n\geq2t+\log_{\DP}\DL$~\cite{knill1997theory}, and already for qubits there exist families of codes whose distance and number of logical qubits are both linear in the blocklength~\cite{calderbank1996good}.
The quadratic overhead is the price of permutation invariance, and its origin is visible in the packing bound.
The symmetric subspace has dimension $D_{\DP}(n)\approx\frac{n^{\DP-1}}{(\DP-1)!}$, which is only polynomial in $n$, and it has to accommodate $\DL$ orthogonal copies of the $D_{\DP}(u)^2\approx\frac{u^{2(\DP-1)}}{((\DP-1)!)^2}$ errors acting on $u$ qudits, where $u$ is proportional to $t$.

\subsection{Linear distance requires a growing local dimension}
A family of codes is asymptotically good only if its distance grows linearly with its blocklength.
By \cref{cor:cas_bnd}, this is impossible for PI codes of a fixed local dimension.
The Casimir bound quantifies what is needed instead.
As $(t+1)(t+\DP)>t^2$ and $\frac{\DL-1}{\DL}\geq\frac{1}{2}$, \cref{cor:cas_bnd} can be read as a lower bound on the local dimension,
\begin{equation}\label{eq:local_dim_bound}
    \DP-1>\frac{t^2}{2n}.
\end{equation}
Hence, if a family of PI codes corrects a constant fraction of deletions, $t\geq\delta n$ for some $\delta>0$, then necessarily
\begin{equation}
    \DP-1>\frac{\delta^2}{2}n.
\end{equation}
The physical local dimension has to grow as $q=\Omega(n)$.
To the best of our knowledge, this strange behaviour is unique to PI (equivalently, bosonic or spin) codes: for codes without such restrictive codespace symmetries a large local dimension can be convenient, but it is never necessary for a linear distance scaling, whereas for PI codes it is the only way to achieve one.

The packing bound makes a similar but stronger statement, which also involves the logical dimension.
By \cref{thrm:almost_optimal_scaling}, a family with $t\geq\delta n$ must satisfy
\begin{equation}
    \frac{\DP-1}{\DL^{1/(\DP-1)}}\geq\frac{\delta^2}{128e}n.
\end{equation}
The physical local dimension thus has to grow proportionally to $n\,\DL^{1/(\DP-1)}$, and not only to the blocklength~$n$.
Equivalently, the logical dimension of such a family is limited by $\DL\leq\left(\frac{128e(\DP-1)}{\delta^2n}\right)^{\DP-1}$.

Conversely, a linearly growing physical local dimension is also sufficient.
For $\DP-1\geq t$ we have $\frac{D_{\DP}(2t)}{D_{\DP}(t)}=\prod_{j=1}^t\frac{t+j+\DP-1}{t+j}\geq\left(\frac{3}{2}\right)^t$.
Hence $S_{\DP}(\DL,t)\leq3t$ for all $\DL\leq\left(\frac{3}{2}\right)^t$, and \cref{thrm:optimal_upper_bound} shows there exist PI codes with
\begin{equation}
    n\leq96\,t,\qquad\DP-1\geq t,\quad\DL\leq\left(\tfrac{3}{2}\right)^t.
\end{equation}
Altogether, PI codes can have a distance which is linear in the blocklength if and only if their physical local dimension grows at least linearly with the blocklength as well, and such codes can also encode a number of qubits which is linear in the blocklength (i.e.\ they achieve a constant code rate $\frac{\log_2\DL}{n}$ of logical qubits per physical qudit).

\subsection{Bosonic and spin codes}
PI codes are equivalent to Fock state codes and to spin codes~\cite{aydin2025quantumerrorcorrectionsu2}, and our results apply to them directly.
Under this equivalence the basis state of $\sym{n}{\DP}$ labelled by the composition $\lambda$ corresponds to the Fock state of $\DP$ bosonic modes with occupation numbers $(\lambda_0,\dots,\lambda_{\DP-1})$.
An $(n,\DL,\DP,t+1)$ PI code then becomes a bosonic code on $\DP$ modes with total excitation number $n$, which corrects the loss of up to $t$ excitations.
The blocklength is related to the energy of the bosonic code, and the local dimension is its number of modes.

In this language the Casimir bound states that a Fock state code on $\DP$ modes which corrects $t$ losses requires a total excitation number
\begin{equation}
    n>\frac{(\DL-1)(t+1)(t+\DP)}{\DL(\DP-1)}.
\end{equation}
For a fixed number of modes the total excitation number has to grow quadratically with the number of correctable losses, and by \eqref{eq:quadratic_regime} this is optimal.
Increasing the total excitation number of a fixed set of modes therefore only protects against $t=O\left(\sqrt{n}\right)$ losses.
To correct a number of losses which is proportional to the total excitation number, the number of modes has to at least be proportional to the total excitation number as well.
Indeed, rewriting \eqref{eq:local_dim_bound} as
\begin{equation}
    \frac{n}{\DP-1}<2\left(\frac{n}{t}\right)^2
\end{equation}
shows that in a family with $t\geq\delta n$ the average occupation per mode is bounded by a constant.
Asymptotically good Fock state codes can thus only be obtained by adding modes, and not by adding excitations to the existing ones.
This is the regime considered in the codes constructed in~\cite{kreindel2026bosoniclosscodesbounded}, where the number of modes is proportional to the total excitation number and the occupation of each mode is bounded and only a fixed amount of excitations are allowed in each individual mode.
Elimelech Aydin and Barg also construct codes for a similar regime, but with a maximum per-mode excitation proportional to $\log n$~\cite{Elimelech2026asymptoticallygood}.

For $\DP=2$ the symmetric subspace is the spin-$\frac{n}{2}$ representation of $\SU(2)$, and the weights are the ranks of the spherical tensor operators.
The Casimir bound then states that a spin-$J$ code of distance $t+1$ requires $2J>\frac{(\DL-1)(t+1)(t+2)}{\DL}$, so the spin has to grow quadratically with the distance.

\subsection{Tightness and open questions}
\Cref{thrm:cas_bnd_exact} is an identity, so the Casimir bound is as tight as the residuals $H_\Pi$ and $\mathcal{E}_\Pi$ are small.
For $\DL=\DP=2$ it reads $n>\frac{(t+1)(t+2)}{2}$, that is, $n\geq4$ for $t=1$ and $n\geq7$ for $t=2$.
Both values are attained, by the four-qubit code of~\cite{hagiwara2020fourqubitscodequantumdeletion} and by the seven-qubit code of~\cite{pollatsek2004permutationally} respectively.
For large $t$ the bound is $n\geq\frac{t^2}{2}+O(t)$, while the best known analytic constructions for qubits have $n=t^2+O(t)$~\cite{ouyang2014permutation,aydin2024family}.
The constant for the lower bound has also been studied before under different symmetry assumptions, see~\cite{bond2026permutation} and~\cite{manes2026optimaltwomodebosonicloss}.
Here it is conjectured that under these symmetry assumptions the minimum blocklength is given by $n=\left\lceil\frac{3d^2+1}{4}\right\rceil$.
Determining the optimal constant, for instance by controlling the residuals of \cref{thrm:cas_bnd_exact}, is an interesting open problem.

The constants in the lower bound of \cref{thrm:almost_optimal_scaling} and in the upper bound of \cref{thrm:optimal_upper_bound} have not been optimized for, and may be improved upon substantially by tightening the estimates used.
Using a uniform bound on the eigenvalues of $\Phi_u$ in the packing bound (\cref{thrm:pack_bound}), and the subsequent estimates of these eigenvalues both provide very coarse estimates.
Moreover, the upper bound is obtained from a counting argument, and explicit families of codes with optimal scaling in all the parameters remain to be constructed.

A perhaps surprising aspect of the upper bound is how simple the codes are which attain it.
In the construction of Aydin, Albert and Barg~\cite{aydin2025quantumerrorcorrectionsu2}, every codeword is a superposition of basis states of $\sym{n}{\DP}$, so-called Dicke states, that are labelled by partitions.
Their construction works by trivially solving many of the Knill--Laflamme equations~(\ref{thrm:Knill--Laflamme}) by constructing codewords whose partition labels are sufficiently spaced apart with respect to the $\ell^1$ distance.
Afterwards, the remaining equations are solved using convex geometry.
One would expect such a simplification to come at a price, as a general PI code can have many codewords with overlapping supports and satisfy the Knill--Laflamme conditions through cancellations between their amplitudes, without immediately trivializing a significant portion of those equations.
\Cref{cor:optimal_scaling} shows that the price is at most a constant factor in the blocklength, for all values of $\DL$, $\DP$ and $t$.
In this sense the conditions which the construction trivializes come for free, and codes which are not obtained from $\ell^1$ codes can only improve the constant.

It would also be interesting to see if the symmetric Singleton bound and the packing bound can be generalized to the case of intrinsic quantum codes~\cite{kubischta2026macwilliams}.
The operators $\Phi_u$ can be defined for any intrinsic code, and the eigenvalues can be expressed solely in terms of the MacWilliams transform.

\subsection{Related work}\label{sec:related_work}
This project started in March 2026 as a continuation of earlier work done on PI code minimum blocklengths~\cite{bond2026permutation}.
While preparing this manuscript for release, we became aware of a similar recent work on PI code lower bounds and scaling laws~\cite{zhang2026optimallengthspermutationinvariantquantum}.
In particular, their main lower bound corresponds to our \cref{cor:cas_bnd}.
Combining it with an upper bound from a concatenated code construction, they obtain the optimal scaling $n_{\min}(\DL,\DP,t)=\Theta\left(t+\frac{t^2}{\DP-1}\right)$ of the minimum blocklength for every fixed logical dimension $\DL$, where the implicit constants depend on $\DL$.
Their argument for the lower bound is stated through Husimi Q-functions and coherent state symbols.
These functions are a standard tool to analyze anticoherent subspaces (see e.g.~\cite{pereira2017anticoherent, baguette2015anticoherent}).
Anticoherent subspaces are a special case of PI codes due to \cref{lem:const_traced_sys} with $\sigma$ the maximally mixed state.
Our proof of~\cref{thrm:cas_bnd_exact} was discovered independently, and is stated using representation theory and Haar-averages.
By viewing the Husimi Q-function as an example of an $\SU(\DP)$ intertwiner, their proof and ours are completely equivalent.
However our main result (\cref{cor:optimal_scaling}) is strictly stronger as a scaling law, due to its inclusion of the $\DL$-dependence.
Since an increasing logical dimension is of fundamental importance for designing good practical families of codes, we believe this distinguishes our results sufficiently.


\section{Acknowledgements}
We thank Yingkai Ouyang, Arda Aydin, Victor Albert, Marek Miller, Nicolas Resch, and Gavin Brennen for insightful discussions during the early stages of this project.
The Gen-Q programme has received funding from the European Union’s Horizon Europe research and innovation programme under the Marie Sklodowska-Curie grant agreement number 101217386.
This work was supported by the NWO grant NGF.1623.23.025 (``Qudits in theory and experiment'').
A.S.N. is supported by the Dutch Research Council (NWO/OCW) as a part of the Quantum Software Consortium (project number 024.003.037), QDNL (project number NGF.1582.22.030) and ENWXL grant (project number OCENW.XL21.XL21.122). 
VV is supported by The National Quantum Algorithm Academy (NQAA) under Danish e-Infrastructure Cooperation (DeIC), grant reference number 4316-00017B.

\textbf{AI disclosure.}
This work was developed through extensive and iterative interactions with large language models (LLMs), using the models developed by OpenAI and Anthropic.
LLMs were used in the development of proof strategies, to carry out numerical tests, and to find relevant and related works existing in the literature.
LLMs were also used in the preparation of this manuscript by providing feedback and making minor edits.
The authors independently verified and rewrote all the proofs that were LLM generated, and take full responsibility for the results and claims.

\clearpage

\printbibliography

\clearpage

\markboth{Appendix}{Appendix}

\appendix

\section{Proofs for the Casimir bound}\label{app:casimir}
The purpose of this appendix is to define the Dirichlet energy, and to collect the deferred proofs of \cref{sec:casimir_bound}.
We use the notation introduced there.

\subsection{Weights of operators on the symmetric subspace}\label{app:cas_weights}
\begin{proof}[Proof of \cref{lem:im_of_iota}]
    As $\iota_t^n\left(U^{\otimes t}X\left(U^\dagger\right)^{\otimes t}\right)=U^{\otimes n}\iota_t^n\left(X\right)\left(U^\dagger\right)^{\otimes n}$, we have that $\iota_t^n$ is an intertwiner.
    By \cref{lem:dec_of_end_rep} on $t$ qudits, $\End\left(\sym{t}{\DP}\right)\cong\bigoplus_{\ell=0}^t\mathcal{N}^{\DP}_{\ell,t}$, where $\mathcal{N}^{\DP}_{\ell,t}\cong\mathcal{N}^{\DP}_{\ell,n}$ as they have the same highest weight.
    By Schur's lemma, $\iota_t^n$ must map $\mathcal{N}^{\DP}_{\ell,t}$ into $\mathcal{N}^{\DP}_{\ell,n}$, so $\im(\iota_t^n)\subseteq\bigoplus_{\ell=0}^t\mathcal{N}^{\DP}_{\ell,n}$, with equality when $\iota_t^n$ is injective.
    To show injectivity, suppose $\iota_t^n(X)=0$.
    Then in particular $\bra{\psi^{\otimes n}}\iota_t^n(X)\ket{\psi^{\otimes n}}=\bra{\psi^{\otimes t}}X\ket{\psi^{\otimes t}}=0$ for all states $\ket{\psi}\in\mathbb C^\DP$.
    However, then also $\Tr[XH]=0$ for any $H$ supported on the symmetric subspace, as the coherent states $\ket{\psi^{\otimes t}}\bra{\psi^{\otimes t}}$ span $\End\left(\sym{t}{\DP}\right)$.
    Therefore $X=0$, and thus $\iota_t^n$ is injective.
\end{proof}

\begin{proof}[Proof of \cref{lem:KL_operator_form}]
    The Kraus operators of the $t$-deletion error channel are given by $E_x:=\bra{x}\otimes I^{\otimes(n-t)}$ for $x\in[\DP]^t$.
    The Knill--Laflamme conditions state that
    \begin{equation}
        \Pi E_x^\dagger E_y\Pi=C_{xy}\Pi.
    \end{equation}
    The operators $M_{xy}:=E_x^\dagger E_y$ are exactly the basis of matrix elements $\ket{x}\bra{y}\otimes I^{\otimes(n-t)}$ for the space of operators on the first $t$ qudits.
    For $X=\sum_{xy}\alpha_{xy}\ket{x}\bra{y}$ we therefore set $\lambda_X=\sum_{xy}\alpha_{xy}C_{xy}$.
    Then we conclude
    \begin{equation}
        \Pi\left(X\otimes I^{\otimes(n-t)}\right)\Pi=\lambda_X\Pi.
    \end{equation}
    Finally, from $\Pi P_n=P_n\Pi=\Pi$ and $P_n=P_n\left(P_t\otimes I^{\otimes(n-t)}\right)$ the left hand side equals $\Pi\iota_t^n(P_tXP_t)\Pi$, and we conclude the lemma.
\end{proof}

\begin{proof}[Proof of \cref{lem:pauli_weight_gap}]
    For arbitrary $X$ we have that \[\Tr[A\iota_t^n(X)]=\Tr[A\Pi\iota_t^n(X)\Pi]=\lambda_X\Tr[A]=0.\]
    As the image of $\iota_t^n$ is closed under taking adjoints, we conclude that $A$ is orthogonal to it with respect to the Hilbert--Schmidt inner product.
    By \cref{lem:im_of_iota} this image is exactly the sum of the irreps of weight $\ell\leq t$, and the irreps are mutually orthogonal, so $A_\ell=0$ for all $\ell\leq t$.
\end{proof}

\subsection{The quadratic Casimir}\label{app:cas_casimir}
The quadratic Casimir for the endomorphism representation (\cref{def:casimir}) has eigenvalues scaling quadratic in the label $\ell$ for the irreps $\mathcal{N}^{\DP}_{\ell,n}$.
\begin{lemma}\label{lem:cas_eig_vals}
    The quadratic Casimir satisfies $C|_{\mathcal{N}^{\DP}_{\ell,n}}=\ell(\ell+\DP-1)$.
\end{lemma}
\begin{proof}
    First we show that $C$ is an $\SU(\DP)$ intertwiner.
    For this we compute
    \begin{align*}
        C\left(U^{\otimes n}X\left(U^\dagger\right)^{\otimes n}\right)=U^{\otimes n}\left(\sum_{i=1}^{\DP^2-1}\left[\left(U^\dagger\right)^{\otimes n}J_iU^{\otimes n},\left[\left(U^\dagger\right)^{\otimes n}J_iU^{\otimes n},X\right]\right]\right)\left(U^\dagger\right)^{\otimes n}.
    \end{align*}
    The matrices $\left(U^\dagger\right)^{\otimes n}J_iU^{\otimes n}$ correspond to a change of basis $T_i\mapsto U^\dagger T_i U$.
    Therefore we may write $U^\dagger T_i U=\sum_j O_{ij} T_j$ for some orthogonal matrix $O$.
    The matrices $J_i$ similarly transform as $J_i\mapsto\sum_j O_{ij}J_j$.
    This yields
    \begin{align*}
        C\left(U^{\otimes n}X\left(U^\dagger\right)^{\otimes n}\right)=U^{\otimes n}\left(\sum_{i,j,k=1}^{\DP^2-1}O_{ij}O_{ik}\left[J_j,\left[J_k,X\right]\right]\right)\left(U^\dagger\right)^{\otimes n}=U^{\otimes n}C(X)\left(U^\dagger\right)^{\otimes n}
    \end{align*}
    where in the last equality we used orthogonality of $O$.
    By Schur's lemma, $C$ must therefore act on each $\mathcal{N}^{\DP}_{\ell,n}$ as some scalar.

    Write $X_\ell=\ket{0^{\otimes\ell}}\bra{1^{\otimes\ell}}$.
    By \cref{lem:dec_of_end_rep} the matrix $B_\ell=\iota_\ell^n\left(X_\ell\right)$ lies in $\mathcal{N}^{\DP}_{\ell,n}$.
    It suffices to compute the action of $C$ on $B_\ell$.
    A direct substitution yields
    \begin{align*}
        C(B_\ell)=P_n\left(\sum_{i=1}^{\DP^2-1}\sum_{j,k=1}^{\ell}\left(T_i^{(j)}T_i^{(k)}X_\ell+X_\ell T_i^{(j)}T_i^{(k)}-2T_i^{(j)}X_\ell T_i^{(k)}\right)\otimes I^{\otimes(n-\ell)}\right)P_n.
    \end{align*}
    Using the standard identities
    \begin{align}
        \sum_{i=1}^{\DP^2-1}T_i\otimes T_i&=\frac{1}{2}\left(F-\frac{I}{\DP}\right),\\
        \sum_{i=1}^{\DP^2-1}T_i^2&=\frac{\DP^2-1}{2\DP}I,
    \end{align}
    where $F$ swaps the two qudits, each of the three terms in the expansion for $C(B_\ell)$ can be computed.
    The first two terms combine to give a scalar contribution of $\frac{\ell(\DP+\ell)(\DP-1)}{\DP}$, while the final term contributes $\frac{\ell^2}{\DP}$.
    Combined the scalar is therefore $\ell(\ell+\DP-1)$.
\end{proof}

\subsection{The Dirichlet energy}\label{app:cas_energy}
\begin{definition}\label{def:star_inner_product}
    For operators $A,B\in\End\left(\sym{n}{\DP}\right)$ we define the star inner product as
    \begin{equation}
        \langle A,B\rangle_\ast:=\Tr\left[\left(A^\dagger \otimes B\right)P_{2n}\right].
    \end{equation}
\end{definition}

\begin{lemma}\label{lem:star_inner_product}
    The star inner product is an $\SU(\DP)$-invariant inner product on $\End\left(\sym{n}{\DP}\right)$.
    In particular, the irreps $\mathcal{N}^{\DP}_{\ell,n}$ are mutually orthogonal with respect to it.
\end{lemma}
\begin{proof}
    Write $\langle A,B\rangle_\ast=\Tr\left[A^\dagger\tau(B)\right]$ with $\tau(B):=\Tr_{2}\left[(I\otimes B)P_{2n}\right]$, where $\Tr_2$ is the partial trace over the second block of $n$ qudits.
    As $P_{2n}$ commutes with $U^{\otimes 2n}$, the star inner product is $\SU(\DP)$-invariant and $\tau$ is an intertwiner.
    By Schur's lemma, $\tau$ must act on each $\mathcal{N}^{\DP}_{\ell,n}$ as some scalar $c_\ell$, so that
    \begin{equation}
        \langle A,B\rangle_\ast=\sum_{\ell=0}^nc_\ell\Tr\left[A_\ell^\dagger B_\ell\right].
    \end{equation}
    In particular the irreps are mutually orthogonal, and it remains to show that $c_\ell>0$.
    For this it suffices to compute $\langle B_\ell,B_\ell\rangle_\ast$ for a single nonzero element of $\mathcal{N}^{\DP}_{\ell,n}$, which we choose as $B_\ell=\iota_\ell^n\left(\ket{0^{\otimes\ell}}\bra{1^{\otimes\ell}}\right)$.
    Using $P_{2n}(P_n\otimes P_n)=P_{2n}$ and that $P_{2n}$ commutes with all permutations of the $2n$ qudits, we find
    \begin{equation}
        \langle B_\ell,B_\ell\rangle_\ast=\Tr\left[\left(\ket{1^{\otimes\ell}0^{\otimes\ell}}\bra{0^{\otimes\ell}1^{\otimes\ell}}\otimes I^{\otimes(2n-2\ell)}\right)P_{2n}\right]=\sum_{z\in[\DP]^{2n-2\ell}}\bra{0^{\otimes\ell}1^{\otimes\ell}z}P_{2n}\ket{1^{\otimes\ell}0^{\otimes\ell}z}.
    \end{equation}
    Every term in the sum is strictly positive, as $P_{2n}$ is the average over all permutations of the $2n$ qudits and the two strings are permutations of each other.
    Therefore $c_\ell>0$.
\end{proof}

\begin{definition}\label{def:dirichlet_energy}
    For an operator $A\in\End\left(\sym{n}{\DP}\right)$ we define the Dirichlet energy of $A$ as
    \begin{equation}
        \mathcal{E}(A):=\langle A,C(A)\rangle_\ast.
    \end{equation}
\end{definition}
By \cref{lem:cas_eig_vals,lem:star_inner_product}, the Dirichlet energy takes the form \eqref{eq:energy_weights}.

\begin{definition}\label{def:pauli_residual}
    Let $A$ be a traceless operator supported on the codespace $W$.
    Write $A=\sum\limits_{\ell=0}^nA_\ell$ where $A_\ell\in\mathcal{N}^{\DP}_{\ell,n}$.
    Then we define the Pauli residual of $A$ as
    \begin{equation}
        H(A):=\sum_{\ell=t+1}^n\left(\ell(\ell+\DP-1)-(t+1)(t+\DP)\right)\lVert A_\ell\rVert_\ast^2.
    \end{equation}
\end{definition}

\begin{lemma}\label{lem:pauli_bound}
    Let $A$ be any traceless operator on the codespace.
    That is, $\Pi A\Pi=A$ and $\Tr[A]=0$.
    Then
    \begin{equation}
        \mathcal{E}(A)=(t+1)(t+\DP)\lVert A\rVert_\ast^2+H(A)
    \end{equation}
    where $H(A)\geq0$ is the Pauli residual of $A$.
\end{lemma}
\begin{proof}
    By \cref{lem:pauli_weight_gap} only the terms with $\ell\geq t+1$ contribute to \eqref{eq:energy_weights} and to $\lVert A\rVert_\ast^2=\sum_{\ell}\lVert A_\ell\rVert_\ast^2$.
    The lemma then follows directly from monotonicity of $\ell\mapsto\ell(\ell+\DP-1)$.
\end{proof}

Using the Dirichlet energy we can state the main lemma of importance that allows us to derive bounds for the blocklength.
\begin{lemma}\label{lem:pure_state_bound}
    Let $Q\in\End\left(\sym{n}{\DP}\right)$ be a rank 1 projector.
    Then
    \begin{equation}
        \mathcal{E}(Q)=\frac{n(\DP-1)}{2}\lVert Q\rVert_\ast^2.
    \end{equation}
\end{lemma}
\begin{proof}
    Write $Q=\ket{\psi}\bra{\psi}$.
    Expanding yields $C(Q)=\sum\limits_{i=1}^{\DP^2-1}\left(J_i^2Q+QJ_i^2-2J_iQJ_i\right)$.
    For the first term cyclicity of the trace gives
    \begin{align*}
        \sum_{i=1}^{\DP^2-1}\langle Q,J_i^2Q\rangle_\ast=\sum_{i=1}^{\DP^2-1}\bra{\psi^{\otimes 2}}P_{2n}(I\otimes J_i^2)\ket{\psi^{\otimes 2}}.
    \end{align*}
    Analogous to in \cref{lem:cas_eig_vals} taking the sum over $i$ yields $\frac{n(\DP+n)(\DP-1)}{2\DP}\lVert Q\rVert_\ast^2$, and so does the term corresponding to $QJ_i^2$.
    The only term that needs more careful consideration is the crossterm.
    For this we compute
    \begin{align*}
        \sum_{i=1}^{\DP^2-1}\langle Q,J_iQJ_i\rangle_\ast=\sum_{i=1}^{\DP^2-1}\bra{\psi^{\otimes 2}}(I\otimes J_i)P_{2n}(I\otimes J_i)\ket{\psi^{\otimes 2}}.
    \end{align*}
    Now write $F$ the operator which swaps the two blocks of $n$ qudits.
    As this is a permutation operator, $P_{2n}F=P_{2n}$.
    Therefore, substituting $P_{2n}=\frac{P_{2n}}{2}(I+F)$ in the above sum, we find
    \begin{align*}
        \sum_{i=1}^{\DP^2-1}\langle Q,J_iQJ_i\rangle_\ast=\frac{1}{2}\sum_{i=1}^{\DP^2-1}\bra{\psi^{\otimes 2}}(I\otimes J_i)P_{2n}(I\otimes J_i+J_i\otimes I)\ket{\psi^{\otimes 2}}.
    \end{align*}
    Note now that $J_i\otimes I+I\otimes J_i=\sum_{j=1}^{2n}T_i^{(j)}$.
    Applying the same construction to the left of the projector, we find
    \begin{align*}
        \sum_{i=1}^{\DP^2-1}\langle Q,J_iQJ_i\rangle_\ast=\frac{1}{4}\sum_{i=1}^{\DP^2-1}\bra{\psi^{\otimes 2}}\left(J_i^{(2n)}\right)^2P_{2n}\ket{\psi^{\otimes 2}}
    \end{align*}
    where with $J_i^{(2n)}$ we now denote it corresponds to the $J_i$ operators defined before but on the $2n$ qudit space.
    Taking the sum over $i$ we similarly find it results in $\frac{2n(\DP+2n)(\DP-1)}{8\DP}\lVert Q\rVert_\ast^2$.
    Combining the three terms yields
    \begin{align*}
        \frac{\langle Q,C(Q)\rangle_\ast}{\lVert Q\rVert_\ast^2}=\frac{2n(\DP+n)(\DP-1)-n(\DP+2n)(\DP-1)}{2\DP}=\frac{n(\DP-1)}{2}.
    \end{align*}
\end{proof}

\Cref{lem:pauli_bound,lem:pure_state_bound} are not directly compatible due to the first holding only for traceless operators, and the other only for rank 1 projectors.
To bridge the gap between them, we use Haar-averages over the set of pure states.
\begin{lemma}\label{lem:avg_zero_trace}
    Assume the codespace projector $\Pi$ has rank $\DL$.
    Let $\psi$ denote a Haar-random state on the codespace $W$.
    Write $\rho_\psi=\ket{\psi}\bra{\psi}$.
    Then we have
    \begin{equation}
        \mathbb{E}_{\psi}\left[\left\lVert \rho_\psi-\frac{\Pi}{\DL}\right\rVert_\ast^2\right]=\frac{\DL-1}{2\DL}\mathbb{E}_\psi\left[\lVert \rho_\psi\rVert_\ast^2\right].
    \end{equation}
\end{lemma}
\begin{proof}
    We start with the RHS and compute
    \begin{align*}
        \mathbb{E}_\psi\left[\lVert \rho_\psi\rVert_\ast^2\right]&=\mathbb{E}_\psi\left[\Tr\left[(\rho_\psi\otimes \rho_\psi)P_{2n}\right]\right].
    \end{align*}
    Next we use the second moment for Haar random states given by
    \begin{equation}
        \mathbb{E}_\psi\left[\rho_\psi^{\otimes 2}\right]=\frac{(\Pi\otimes\Pi)(I+F)}{\DL(\DL+1)}.
    \end{equation}
    Here $F$ is again the SWAP matrix.
    As $FP_{2n}=P_{2n}$, this gives
    \begin{equation}\label{eq:haar_norm}
        \mathbb{E}_\psi\left[\lVert\rho_\psi\rVert_\ast^2\right]=\frac{2\DL}{\DL+1}\Tr\left[\left(\frac{\Pi}{\DL}\otimes\frac{\Pi}{\DL}\right) P_{2n}\right]=\frac{2\DL}{\DL+1}\left\lVert\frac{\Pi}{\DL}\right\rVert_\ast^2.
    \end{equation}
    Next we compute
    \begin{align*}
        \mathbb{E}_{\psi}\left[\left\lVert \rho_\psi-\frac{\Pi}{\DL}\right\rVert_\ast^2\right]&=\mathbb{E}_\psi\left[\Tr\left[\left( \rho_\psi-\frac{\Pi}{\DL}\right)^{\otimes 2}P_{2n}\right]\right]\\
        &=\mathbb{E}_\psi\left[\lVert\rho_\psi\rVert_\ast^2\right]-\left\lVert\frac{\Pi}{\DL}\right\rVert_\ast^2,
    \end{align*}
    where in the final equality we swapped the trace and expectation for the crossterms and used that $\mathbb{E}_\psi\left[\rho_\psi\right]=\frac{\Pi}{\DL}$.
    Combining the equalities yields the lemma directly.
\end{proof}

\subsection{Proof of the Casimir bound}\label{app:cas_proof}
\begin{proof}[Proof of \cref{thrm:cas_bnd_exact}]
    By \cref{lem:pure_state_bound} the expectation of the $\ast$-norm and the Dirichlet energy are related by
    \begin{align*}
        \frac{n(\DP-1)}{2}\mathbb{E}_\psi\left[\lVert \rho_\psi\rVert_\ast^2\right]&=\mathbb{E}_\psi\left[\mathcal{E}\left(A_\psi+\frac{\Pi}{\DL}\right)\right]\\
        &=\mathbb{E}_\psi\left[\mathcal{E}(A_\psi)+\mathcal{E}\left(\frac{\Pi}{\DL}\right)+\left\langle A_\psi,C\left(\frac{\Pi}{\DL}\right)\right\rangle_\ast+\left\langle\frac{\Pi}{\DL},C(A_\psi)\right\rangle_\ast\right].
    \end{align*}
    By linearity of the expectation, the trace, and $C$, the third and fourth term vanish as $\mathbb{E}_\psi[A_\psi]=0$.
    This is \eqref{eq:energy_split}.

    Next examine the Dirichlet energy of the traceless part.
    For this we combine \cref{lem:pauli_bound} and \cref{lem:avg_zero_trace} to conclude
    \begin{align*}
        \mathbb{E}_\psi[\mathcal{E}(A_\psi)]=\frac{(\DL-1)(t+1)(t+\DP)}{2\DL}\mathbb{E}_\psi\left[\lVert \rho_\psi\rVert_\ast^2\right]+\mathbb{E}_\psi\left[H(A_\psi)\right].
    \end{align*}
    Note that $\mathbb{E}_\psi\left[\lVert\rho_\psi\rVert_\ast^2\right]>0$ by \cref{lem:star_inner_product}.
    Therefore, we find that
    \begin{equation}
        n=\frac{\DL-1}{\DL(\DP-1)}(t+1)(t+\DP)+\frac{2\mathbb{E}_\psi[H(A_\psi)]}{(\DP-1)\mathbb{E}_\psi[\lVert\rho_\psi\rVert_\ast^2]}+\frac{2\mathcal{E}\left(\frac{\Pi}{\DL}\right)}{(\DP-1)\mathbb{E}_\psi[\lVert\rho_\psi\rVert_\ast^2]}.
    \end{equation}
    Finally, by \eqref{eq:haar_norm} it holds that $\mathbb{E}_\psi[\lVert\rho_\psi\rVert_\ast^2]=\frac{2\DL}{\DL+1}\left\lVert\frac{\Pi}{\DL}\right\rVert_\ast^2$.
    Substituting, we conclude
    \begin{equation}
        n=\frac{\DL-1}{\DL(\DP-1)}(t+1)(t+\DP)+H_\Pi+\mathcal{E}_\Pi.
    \end{equation}
    Finally $H_\Pi\geq0$ as $H(A_\psi)\geq0$ for all pure states $\ket{\psi}$.
    By \eqref{eq:energy_weights} and positivity of the eigenvalues of the Casimir operator for $\ell\geq1$, we have that $\mathcal{E}_\Pi=0$ iff $\Pi\in\mathcal{N}^{\DP}_{0,n}$, that is, iff $\Pi$ is the projector on the entire symmetric subspace.
    However, one can easily see that
    \begin{align*}
        \bra{0^{\otimes n}}\iota_1^n(\ket{0}\bra{0})\ket{0^{\otimes n}}&=1,\\
        \bra{1^{\otimes n}}\iota_1^n(\ket{0}\bra{0})\ket{1^{\otimes n}}&=0.
    \end{align*}
    By \cref{lem:KL_operator_form} the entire symmetric subspace thus does not define an error correcting code, and thus $\mathcal{E}_\Pi>0$.
\end{proof}

\section{Proofs for the packing bound}\label{app:packing}
The purpose of this appendix is to collect the deferred proofs of \cref{sec:packing_bound}.
We use the notation introduced there.
The first two subsections contain the proofs related to the symmetric Singleton bound and to the packing bound itself.
The third subsection contains the relevant computations for the eigenvalues of the packing operator, and the fourth the proofs for the final lower bounds.

\subsection{The symmetric Singleton bound}\label{app:pack_singleton}
\begin{proof}[Proof of \cref{lem:const_traced_sys}]
    As $VV^\dagger=\Pi$ and $\Pi P_n=\Pi$, we have $\Pi\iota_t^n(X)\Pi=VV^\dagger\left(X\otimes I^{\otimes(n-t)}\right)VV^\dagger$.
    By \cref{lem:KL_operator_form} and $V^\dagger V=I_{\DL}$, the code therefore corrects $t$ deletions if and only if for every $X\in\End\left(\sym{t}{\DP}\right)$ there is a constant $\lambda_X$ such that
    \begin{equation}\label{eq:KL_isometry}
        V^\dagger\left(X\otimes I^{\otimes(n-t)}\right)V=\lambda_XI_{\DL}.
    \end{equation}
    Now let $\rho$ be a state on $\mathbb{C}^{\DL}$.
    As $V\rho V^\dagger$ is supported on $\sym{n}{\DP}$, its reduced state on the first $t$ qudits is supported on $\sym{t}{\DP}$, and is thus determined by the expectation values
    \begin{equation}
        \Tr\left[X\Tr_{n-t}[V\rho V^\dagger]\right]=\Tr\left[V^\dagger\left(X\otimes I^{\otimes(n-t)}\right)V\rho\right],\qquad X\in\End\left(\sym{t}{\DP}\right).
    \end{equation}
    If \eqref{eq:KL_isometry} holds, the right hand side equals $\lambda_X$ for all $\rho$, so the reduced state does not depend on $\rho$.
    Conversely, if $\Tr_{n-t}[V\rho V^\dagger]=\sigma$ for all states $\rho$, then $V^\dagger\left(X\otimes I^{\otimes(n-t)}\right)V$ has the same expectation value $\Tr[X\sigma]$ in every state, and is therefore equal to $\Tr[X\sigma]I_{\DL}$.
    The state $\sigma$ can be explicitly determined by choosing $\rho=\frac{I_{\DL}}{\DL}$, as $\sigma=\Tr_{n-t}\left[\frac{\Pi}{\DL}\right]$.

    In the language of~\cite{beny2010general}, the channel $\rho\mapsto\Tr_{n-t}[V\rho V^\dagger]$ is the complementary channel of encoding followed by the deletion of $t$ qudits, and the lemma states that the errors are correctable if and only if this complementary channel is constant.
\end{proof}

\begin{lemma}\label{app:maxi_mixed_entropy}
    Let $\rho=\frac{\Pi}{\DL}$ be the maximally mixed state on the codespace of a PI code correcting $t$ deletions.
    Partition the qudits into a system $A$ containing the first $n-t$ qudits, and $B$ containing the other $t$ qudits.
    Then the entropy relation
    \begin{equation}
        S(\rho_A)-S(\rho_B)=\log\DL
    \end{equation}
    holds, where $S$ denotes the von Neumann entropy.
\end{lemma}
\begin{proof}
    Choose an orthonormal basis $\{\ket{c_i}\}_{i=1}^{\DL}$ for the codespace.
    Consider the purification $\ket{\psi_{ABR}}=\frac{1}{\sqrt{\DL}}\sum_{i=1}^{\DL}\ket{c_i}\otimes\ket{i}$ of $\rho$, where $R$ is a system of size $|R|=\DL$.
    By purity, it holds that $S(\rho_A)=S(\rho_{BR})$.
    Then
    \begin{align*}
        \rho_{BR}=\frac{1}{\DL}\sum_{i,j=1}^{\DL}\Tr_{A}[\ket{c_i}\bra{c_j}]\otimes\ket{i}\bra{j}.
    \end{align*}
    By the Knill--Laflamme conditions in the form of \cref{lem:const_traced_sys} and linearity, the first factor of the tensor product is $\delta_{ij}\sigma$ with $\sigma=\rho_B$, such that
    \begin{align*}
        \rho_{BR}=\rho_B\otimes\frac{I_R}{\DL}.
    \end{align*}
    Taking the entropy we conclude $S(\rho_A)=S(\rho_B)+\log \DL$.
\end{proof}
One more ingredient is needed for the Singleton bound, which is obtained from comparing a state to the maximally mixed state on the entire symmetric subspace.
\begin{lemma}\label{app:kul_leib_identity}
    Let $\pi_n=\frac{P_n}{D_{\DP}(n)}$ be the maximally mixed state on the symmetric subspace $\sym{n}{\DP}$.
    Then, for any state $\rho$ supported on the symmetric subspace it holds that
    \begin{equation}
        D(\rho\Vert\pi_n)=\log D_{\DP}(n)- S(\rho),
    \end{equation}
    where $D(\rho\Vert\sigma)=\Tr[\rho\log\rho]-\Tr[\rho\log\sigma]$ is the relative entropy.
\end{lemma}
\begin{proof}
    Follows directly from the fact that $\supp(\rho)\subseteq \supp(\pi_n)$, so
    \begin{align*}
        D(\rho\Vert\pi_n)=-\Tr[\rho\log\pi_n]-S(\rho).
    \end{align*}
    But $\log\pi_n$ is exactly $-\log D_{\DP}(n)$ multiplied by the identity on the symmetric subspace.
\end{proof}

\begin{proof}[Proof of \cref{thrm:sym_sing_bound}]
    Let $\rho=\frac{\Pi}{\DL}$ be the maximally mixed state on the codespace.
    Partition the qudits into a system $A$ consisting of the first $n-t$ qudits, and $B$ the final $t$ qudits.
    As $\rho$ is supported on $\sym{n}{\DP}$, the reduced states $\rho_A$ and $\rho_B$ are supported on $\sym{n-t}{\DP}$ and $\sym{t}{\DP}$ respectively.
    By \cref{app:kul_leib_identity} it holds that
    \begin{align*}
        D(\rho_A\Vert\pi_{n-t})&=\log D_{\DP}(n-t)-S(\rho_A),\\
        D(\rho_B\Vert\pi_{t})&=\log D_{\DP}(t)-S(\rho_B).
    \end{align*}
    Next, apply the data processing inequality using the channel $\Tr_{n-2t}$ which traces out all but $t$ of the qudits of $A$.
    By the usual Singleton bound~\cite{knill1997theory}, $n>2t$ so this is well-defined.
    By the permutation invariance of $\rho$ we have $\Tr_{n-2t}[\rho_A]=\rho_B$.
    Moreover $\Tr_{n-2t}[\pi_{n-t}]=\pi_t$, as this reduced state is supported on $\sym{t}{\DP}$ and commutes with $U^{\otimes t}$ for all $U\in \SU(\DP)$, so by Schur's lemma it is proportional to $P_t$.
    The data processing inequality therefore yields
    \begin{align*}
        D(\rho_A\Vert\pi_{n-t})\geq D(\rho_B\Vert\pi_t).
    \end{align*}
    Combining the three relations we conclude that
    \begin{align*}
        \log D_{\DP}(n-t)-\log D_{\DP}(t)\geq S(\rho_A)-S(\rho_B)=\log\DL,
    \end{align*}
    where the final equality is \cref{app:maxi_mixed_entropy}.
    Exponentiating we conclude \[\frac{D_{\DP}(n-t)}{D_{\DP}(t)}\geq\DL.\]
\end{proof}

\subsection{The packing bound}\label{app:pack_bound}
\begin{lemma}\label{app:filt_err_alg}
    Suppose $i+j\leq n$.
    Then
    \begin{equation}
        \mathcal{A}^n_i\mathcal{A}^n_j\subseteq\mathcal{A}^n_{i+j}.
    \end{equation}
\end{lemma}
\begin{proof}
    A direct computation yields
    \begin{align*}
        \iota_i^n(X)\iota_j^n(Y)=P_n(X\otimes I^{\otimes(n-i)})P_n(Y\otimes I^{\otimes (n-j)})P_n.
    \end{align*}
    Expand the middle projector as the average $P_n=\frac{1}{n!}\sum_{\sigma}\sigma$ over the permutations of the $n$ qudits.
    Using $\sigma P_n=P_n$, the term corresponding to $\sigma$ is $P_nZ_\sigma P_n$ with $Z_\sigma:=(X\otimes I^{\otimes(n-i)})\,\sigma(Y\otimes I^{\otimes (n-j)})\sigma^{-1}$.
    The operator $\sigma(Y\otimes I^{\otimes (n-j)})\sigma^{-1}$ acts on $j$ of the qudits, so $Z_\sigma$ acts on at most $i+j$ qudits for every permutation $\sigma$.
    As $P_n$ commutes with all permutations, we may move these qudits to the first $i+j$ positions, so that $P_nZ_\sigma P_n=P_n\left(Z\otimes I^{\otimes(n-i-j)}\right)P_n$ for some operator $Z$ on $i+j$ qudits.
    Finally $P_n=P_n\left(P_{i+j}\otimes I^{\otimes(n-i-j)}\right)$ shows that this equals $\iota_{i+j}^n\left(P_{i+j}ZP_{i+j}\right)$.
    Therefore, each term lies in the image of $\iota_{i+j}^n$, and thus so does the sum over all permutations.
\end{proof}

\begin{proof}[Proof of \cref{lem:pack_op_equi}]
    Let $\{B_i\}$ and $\{B_i'\}$ be two Hilbert--Schmidt orthonormal bases of $\mathcal{A}^n_u$.
    Then there must exist some unitary matrix $v$ such that $B_i'=\sum_k v_{ik}B_k$, and
    \begin{align*}
        \sum_{i}B_i'X\left(B_i'\right)^\dagger=\sum_{i,k,l}v_{ik}\overline{v}_{il}B_kXB_l^\dagger=\sum_kB_kXB_k^\dagger.
    \end{align*}
    Therefore $\Phi_u$ is independent of the chosen basis.

    Next, for simplicity write $U=U'^{\otimes n}$ with $U'\in \SU(\DP)$.
    As $\iota_u^n$ is an intertwiner, the transformation $B_i\mapsto U^\dagger B_iU$ preserves $\mathcal{A}^n_u$, and the Hilbert--Schmidt inner product is invariant under it.
    Therefore $\{U^\dagger B_iU\}$ is again an orthonormal basis of $\mathcal{A}^n_u$, and we conclude that
    \begin{align*}
        \Phi_u(UXU^\dagger)&=\frac{D_{\DP}(n)}{D_{\DP}(u)^2}\sum_{i}UU^\dagger B_iUXU^\dagger B_i^\dagger UU^\dagger\\
        &=\frac{D_{\DP}(n)}{D_{\DP}(u)^2}\,U\left(\sum_{i}\left(U^\dagger B_iU\right)X\left(U^\dagger B_iU\right)^\dagger\right)U^\dagger\\
        &=U\Phi_u(X)U^\dagger.
    \end{align*}

    Finally we verify the normalization.
    By the equivariance, $\sum_iB_iB_i^\dagger$ commutes with $U'^{\otimes n}$ for all $U'\in \SU(\DP)$.
    As the symmetric subspace is an irreducible representation, by Schur's lemma it is a multiple of $P_n$, and its trace is $\sum_i\lVert B_i\rVert_{HS}^2=D_{\DP}(u)^2$.
    As $\mathcal{A}^n_u$ is closed under taking adjoints, $\{B_i^\dagger\}$ is also an orthonormal basis, and we conclude
    \begin{equation}\label{eq:basis_completeness}
        \sum_iB_iB_i^\dagger=\sum_iB_i^\dagger B_i=\frac{D_{\DP}(u)^2}{D_{\DP}(n)}P_n.
    \end{equation}
    In particular $\Phi_u(P_n)=P_n$.
\end{proof}

\begin{proof}[Proof of \cref{thrm:pack_bound}]
    Choose an orthonormal basis $\ket{i_L}$ for $i=1,\dots,\DL$ for the codespace.
    Choose a basis $\{B_\alpha\}_{\alpha=1}^{D_{\DP}(u)^2}$ for $\mathcal{A}_u^n$, orthonormal with respect to the Hilbert--Schmidt inner product, and let $\Phi_u$ be the packing operator.
    By \cref{app:filt_err_alg} the products $B_\alpha^\dagger B_\beta$ lie in $\mathcal{A}^n_{2u}\subseteq\mathcal{A}^n_{2t}$, and thus correspond to correctable errors.
    By the Knill--Laflamme conditions (\cref{lem:KL_operator_form}) there then exists some matrix $\lambda$ such that $\Pi B_\alpha^\dagger B_\beta\Pi=\lambda_{\alpha\beta}\Pi$, that is,
    \begin{equation}\label{eq:KL_packing}
        \bra{i_L}B_\alpha^\dagger B_\beta\ket{j_L}=\delta_{ij}\lambda_{\alpha\beta}.
    \end{equation}
    Define $V_i:=\spn\{B_\alpha\ket{i_L}\}_{\alpha=1}^{D_{\DP}(u)^2}$, and note that by the equation above $V_i\perp V_j$ when $i\neq j$.

    \emph{The norm in terms of the overlaps.}
    We compute
    \begin{align*}
        \left\lVert\Phi_u\left(\frac{\Pi}{\DL}\right)\right\rVert_{HS}^2&=\frac{D_{\DP}(n)^2}{D_{\DP}(u)^4\DL^2}\sum_{\alpha,\beta}\Tr\left[B_\alpha\Pi B_\alpha^\dagger B_\beta\Pi B_\beta^\dagger\right]\\
        &=\frac{D_{\DP}(n)^2}{D_{\DP}(u)^4\DL^2}\sum_{i,j=1}^{\DL}\sum_{\alpha,\beta}\lvert\bra{i_L}B_\alpha^\dagger B_\beta\ket{j_L}\rvert^2\\
        &=\frac{D_{\DP}(n)^2}{D_{\DP}(u)^4\DL}\sum_{\alpha,\beta}\lvert\lambda_{\alpha\beta}\rvert^2.
    \end{align*}
    In the second line we expanded $\Pi=\sum_i\ket{i_L}\bra{i_L}$, and in the third we used \eqref{eq:KL_packing}: the terms with $i\neq j$ vanish by the orthogonality of the $V_i$, and the $\DL$ remaining terms are equal.

    \emph{An upper bound on the overlaps.}
    Taking the trace of $\Pi B_\alpha^\dagger B_\beta\Pi=\lambda_{\alpha\beta}\Pi$ gives $\lambda_{\alpha\beta}=\left\langle\frac{\Pi}{\DL},B_\alpha^\dagger B_\beta\right\rangle_{HS}$.
    Write $\Pi=\sum_{\ell=0}^n\Pi_\ell$ with $\Pi_\ell\in\mathcal{N}^{\DP}_{\ell, n}$ and $\Pi_{\leq k}=\sum_{\ell=0}^k\Pi_\ell$.
    As $B_\alpha^\dagger B_\beta\in\mathcal{A}_{2u}^n$ and the irreps are mutually orthogonal, only the projection $\Pi_{\leq2u}$ of $\Pi$ on $\mathcal{A}_{2u}^n$ contributes.
    A quick rewrite then yields
    \begin{align*}
        \lambda_{\alpha\beta}=\left\langle\frac{\Pi_{\leq 2u}}{\DL},B_\alpha^\dagger B_\beta\right\rangle_{HS}=\frac{1}{\DL}\Tr\left[\left(B_\alpha\Pi_{\leq 2u}\right)^\dagger B_\beta\right]=\left\langle B_\alpha\frac{\Pi_{\leq 2u}}{\DL},B_\beta\right\rangle_{HS}.
    \end{align*}
    Next we exploit the orthonormality of the $B_\beta$.
    For every fixed $\alpha$, Bessel's inequality bounds $\sum_\beta\lvert\lambda_{\alpha\beta}\rvert^2$ by the norm of $B_\alpha\frac{\Pi_{\leq2u}}{\DL}$, and therefore
    \begin{align*}
        \sum_{\alpha,\beta}\lvert\lambda_{\alpha\beta}\rvert^2&\leq\sum_{\alpha}\left\lVert B_\alpha\frac{\Pi_{\leq 2u}}{\DL}\right\rVert_{HS}^2\\
        &=\Tr\left[\frac{\Pi_{\leq 2u}^\dagger}{\DL}\left(\sum_\alpha B_\alpha^\dagger B_\alpha\right)\frac{\Pi_{\leq 2u}}{\DL}\right]\\
        &=\frac{D_{\DP}(u)^2}{D_{\DP}(n)}\left\lVert\frac{\Pi_{\leq 2u}}{\DL}\right\rVert_{HS}^2,
    \end{align*}
    where the last equality is \eqref{eq:basis_completeness}.
    Putting everything together, we conclude
    \begin{equation}\label{eq:pack_upper}
        \DL \left\lVert\Phi_u\left(\frac{\Pi}{\DL}\right)\right\rVert_{HS}^2\leq\frac{D_{\DP}(n)}{D_{\DP}(u)^2}\left\lVert\frac{\Pi_{\leq 2u}}{\DL}\right\rVert_{HS}^2.
    \end{equation}

    \emph{A lower bound from the eigenvalues.}
    As $\Phi_u$ is an $\SU(\DP)$ intertwiner by \cref{lem:pack_op_equi}, it must act on the $\Pi_\ell$ as a scalar $\phi_\ell$.
    By the orthogonality of the irreps, and letting $b$ be as in the theorem statement, we find
    \begin{equation*}
        \left\lVert\Phi_u\left(\frac{\Pi}{\DL}\right)\right\rVert_{HS}^2=\sum_{\ell=0}^n\lvert\phi_\ell\rvert^2\left\lVert\frac{\Pi_\ell}{\DL}\right\rVert_{HS}^2\geq b^2\left\lVert\frac{\Pi_{\leq 2u}}{\DL}\right\rVert_{HS}^2.
    \end{equation*}
    Comparing with \eqref{eq:pack_upper} and dividing by $\left\lVert\frac{\Pi_{\leq 2u}}{\DL}\right\rVert_{HS}^2$, we can conclude
    \begin{equation*}
        \DL D_{\DP}(u)^2 \leq\frac{D_{\DP}(n)}{b^2}.
    \end{equation*}
    Here we used that the norm is nonzero as the term $\Pi_0=\frac{\DL}{D_{\DP}(n)}P_n$ is nonzero.
\end{proof}

\subsection{The eigenvalues of the packing operator}\label{app:pack_evs}
\begin{proof}[Proof of \cref{lem:evs_of_packing_op}]
    By \eqref{eq:pack_op_twirls} we can write $\Phi_u$ as a sum of twirl operators on the irreps.
    By~\cite[Theorem 2]{teixeira2026orthogonal}, the eigenvalue of $\mathcal{T}_j$ on $\mathcal{N}^{\DP}_{\ell,n}$ is exactly
    \begin{equation}
        M_{j\ell}=\frac{d_j}{D_{\DP}(n)}R_j(\lambda_\ell),\qquad R_j(\lambda_\ell):=\hyp{4}{3}{-j,j+\DP-1,-\ell,\ell+\DP-1}{\DP-1,-n,n+\DP}{1},
    \end{equation}
    where $d_j=\dim \mathcal N^{\DP}_{j,n}$.
    The quantities $M_{j\ell}$ are exactly the entries of the MacWilliams transform~\cite{kubischta2026macwilliams,teixeira2026orthogonal}.
    The MacWilliams transform is the basis transformation between the basis where the twirl operators are diagonal, and the basis where the projections on the irreps are diagonal.
    The hypergeometric function is exactly given by the Racah polynomials $R_j(x):=R_j(x;\DP-2,0,n+\DP-1,-n-1)$, which are polynomials of degree $j$ in $x$~\cite[Section 9.2]{koekoek2010hypergeometric}.
    Using this formula, we conclude the eigenvalues of $\Phi_u$ are given by $Q_u(\lambda_\ell)$ where
    \begin{equation}\label{eq:def_Q}
        Q_u(x)=\frac{1}{D_{\DP}(u)^2}\sum_{j=0}^ud_jR_j(x).
    \end{equation}
    In particular $Q_0=R_0=1$, and it remains to show that the $Q_u$ satisfy the recurrence relation \eqref{eq:q_recur_relation}.

    As $\mathcal{A}^n_j=\mathcal{A}^n_{j-1}\oplus\mathcal{N}^{\DP}_{j,n}$ and $D_{\DP}(j-1)=\frac{j}{j+\DP-1}D_{\DP}(j)$, the dimension factors $d_j$ can be easily computed as
    \begin{equation}\label{eq:dim_irrep}
        d_j=D_{\DP}(j)^2-D_{\DP}(j-1)^2=D_{\DP}(j)^2\frac{(\DP-1)(2j+\DP-1)}{(j+\DP-1)^2}=D_{\DP}(j-1)^2\frac{(\DP-1)(2j+\DP-1)}{j^2}
    \end{equation}
    for $j\geq1$, and $d_0=1$.
    By the recurrence relation of the Racah polynomials~\cite[Section 9.2]{koekoek2010hypergeometric}, it holds that
    \begin{equation}
        \begin{split}
            xR_j(x)&=\frac{(n-j)(n+j+\DP)(j+\DP-1)^2}{(2j+\DP-1)(2j+\DP)}(R_j(x)-R_{j+1}(x))\\
            &+\frac{(n-j+1)(n+j+\DP-1)j^2}{(2j+\DP-2)(2j+\DP-1)}(R_j(x)-R_{j-1}(x))
            \end{split}.
    \end{equation}
    Multiplying with $d_j$ and using \eqref{eq:dim_irrep} yields
    \begin{equation}
        \begin{split}
                xd_jR_j(x)&=\frac{D_{\DP}(j)^2(\DP-1)(n-j)(n+j+\DP)}{2j+\DP}(R_j(x)-R_{j+1}(x))\\
                &-\frac{D_{\DP}(j-1)^2(\DP-1)(n-j+1)(n+j+\DP-1)}{2j+\DP-2}(R_{j-1}(x)-R_j(x))
            \end{split}.
    \end{equation}
    The second term is the first term with $j$ replaced by $j-1$, and it vanishes for $j=0$.
    Summing over $j=0,\dots, u$, the sum therefore telescopes, and we conclude
    \begin{equation}\label{eq:xQ_telescoped}
        xQ_u(x)=\frac{(\DP-1)(n-u)(n+u+\DP)}{2u+\DP}(R_u(x)-R_{u+1}(x)).
    \end{equation}
    To turn this into a recursion for the $Q_j$ alone, we express the Racah polynomials in terms of them.
    From equation~\eqref{eq:def_Q} by subtracting $D_{\DP}(u)^2Q_u(x)$ for two consecutive $u$ we see that
    \begin{equation}
        R_j(x)=\frac{D_{\DP}(j)^2Q_j(x)-D_{\DP}(j-1)^2Q_{j-1}(x)}{d_j}.
    \end{equation}
    Substituting in $D_{\DP}(j)^2=d_j+D_{\DP}(j-1)^2$ and \eqref{eq:dim_irrep}, we find
    \begin{equation}
        R_j(x)=Q_j(x)+\frac{j^2}{(\DP-1)(2j+\DP-1)}(Q_j(x)-Q_{j-1}(x)).
    \end{equation}
    Analogously for $R_{j+1}$, with the substitution $D_{\DP}(j)^2=D_{\DP}(j+1)^2-d_{j+1}$ we find
    \begin{equation}
        R_{j+1}(x)=Q_j(x)+\frac{(j+\DP)^2}{(\DP-1)(2j+\DP+1)}(Q_{j+1}(x)-Q_j(x)).
    \end{equation}
    Substituting the above two identities in \eqref{eq:xQ_telescoped} with $u=j$ we find
    \begin{equation}\label{eq:q_recur_symmetric}
        xQ_j(x)=a_j(Q_j(x)-Q_{j+1}(x))+c_j(Q_j(x)-Q_{j-1}(x)),
    \end{equation}
    which is \eqref{eq:q_recur_relation} after solving for $Q_{j+1}(x)$.
\end{proof}

The next lemma is the rigorous counterpart of the damped oscillator picture of \cref{sec:packing_bound}: as long as $\frac{\sqrt{x}}{n}u$ is small compared to $\DP-1$, the polynomial $Q_u(x)$ is still close to its initial value $Q_0=1$.
\begin{lemma}\label{app:rac_pol_low_bnd}
    Let $1\leq u\leq \frac{n}{2}$ and $x\geq 0$, and write $\eta=\frac{\sqrt{8x}}{n}$.
    Then if
    \begin{equation}
        \eta\leq\frac{\DP-1}{u+\DP-1},
    \end{equation}
    then
    \begin{equation}
        Q_u(x)\geq\left(1-\eta\right)^u>0.
    \end{equation}
\end{lemma}
\begin{proof}
    Note that $0\leq \eta<1$ by the assumption.
    Before we prove the lemma, we start by bounding the coefficients appearing in the recursion relation \eqref{eq:q_recur_relation} of $Q$ for $0\leq j\leq u$.
    First note that both terms in the denominator for $a_j$ can be bounded by $2(j+\DP)$, so that
    \begin{equation}
        a_j\geq\frac{(n-j)(n+j+\DP)}{4}\geq\frac{n^2}{8}.
    \end{equation}
    Here the second inequality follows from $n-j\geq\frac{n}{2}$ and $n+j+\DP\geq n$.
    So we conclude $\frac{x}{a_j}\leq\eta^2$.
    Next, we compute the other term in the recursion relation.
    We have
    \begin{align*}
        \frac{c_j}{a_j}&=\frac{j^2}{(j+\DP)^2}\frac{2j+\DP+1}{2j+\DP-1}\\
        &\leq\frac{j^2}{(j+\DP)^2}\frac{j+\DP+1}{j+\DP-1}\\
        &=\frac{j^2}{(j+\DP-1)^2}\frac{(j+\DP+1)(j+\DP-1)}{(j+\DP)^2}\\
        &\leq\frac{j^2}{(j+\DP-1)^2}\\
        &\leq(1-\eta)^2.
    \end{align*}
    In the second line we used that $s\mapsto\frac{s+1}{s-1}$ is decreasing, and in the last line that $\frac{j}{j+\DP-1}=1-\frac{\DP-1}{j+\DP-1}\leq1-\frac{\DP-1}{u+\DP-1}\leq1-\eta$.

    Finally we prove by induction that
    \begin{equation}
        Q_{j+1}(x)\geq(1-\eta)Q_j(x)>0
    \end{equation}
    for all $j=0,\dots, u-1$.
    From this the lemma follows immediately.
    For the base case, we use the recurrence relation alongside $Q_0=1,Q_{-1}=0$ and $c_0=0$ to see
    \begin{equation}
        Q_1(x)=1-\frac{x}{a_0}\geq1-\eta^2\geq 1-\eta>0.
    \end{equation}

    Next assume the induction hypothesis holds for $j-1$, where $1\leq j\leq u-1$.
    Then $Q_j(x)\geq(1-\eta)Q_{j-1}(x)>0$, so that
    \begin{equation}
        \frac{Q_{j-1}(x)}{Q_j(x)}-1\leq\frac{\eta}{1-\eta}.
    \end{equation}
    Therefore
    \begin{align*}
        \frac{Q_{j+1}(x)}{Q_j(x)}&=1-\frac{x}{a_j}-\frac{c_j}{a_j}\left(\frac{Q_{j-1}(x)}{Q_j(x)}-1\right)\\
        &\geq1-\eta^2-(1-\eta)^2\frac{\eta}{1-\eta}\\
        &=1-\eta.
    \end{align*}
\end{proof}

\begin{proof}[Proof of \cref{cor:twirl_evs_lb}]
    We verify the conditions of \cref{app:rac_pol_low_bnd} for $x=\lambda_\ell$ with $0\leq\ell\leq 2u$.
    By the assumptions $1\leq\DP-1\leq u\leq\frac{t}{8}$ and $n\geq\frac{t^2}{2(\DP-1)}\geq4t$, so that $1\leq u\leq\frac{n}{2}$.
    For $0\leq\ell\leq 2u$ we have
    \begin{equation}
        \lambda_\ell\leq2u(2u+\DP-1)\leq\frac{t}{4}\left(\frac{t}{4}+\frac{t}{8}\right)=\frac{3t^2}{32}\leq\frac{t^2}{8}.
    \end{equation}
    Therefore
    \begin{equation}
        \frac{\sqrt{8\lambda_\ell}}{n}\leq\frac{t}{n}\leq\frac{2(\DP-1)}{t}\leq\frac{1}{4}.
    \end{equation}
    Finally, as $u+\DP-1\leq2u\leq\frac{t}{4}$, we check that
    \begin{equation}
        \frac{\sqrt{8\lambda_\ell}}{n}\leq\frac{2(\DP-1)}{t}\leq\frac{\DP-1}{u+\DP-1}.
    \end{equation}
    Therefore the conditions of \cref{app:rac_pol_low_bnd} hold, and we conclude
    \begin{equation}
        Q_u(\lambda_\ell)\geq\left(1-\frac{\sqrt{8\lambda_\ell}}{n}\right)^u\geq\left(1-\frac{2(\DP-1)}{t}\right)^u\geq e^{-4u(\DP-1)/t}\geq e^{-(\DP-1)/2}.
    \end{equation}
    Here we used that by the $\frac{1}{4}$ upper bound we could use $\log(1-y)\geq-2y$, and that $u\leq\frac{t}{8}$.
\end{proof}

\subsection{The lower bound on the blocklength}\label{app:pack_scaling}
\begin{proof}[Proof of \cref{thrm:almost_optimal_scaling}]
    First apply the symmetric Singleton bound (\cref{thrm:sym_sing_bound}) to find
    \begin{equation}
        \DL\leq\frac{D_{\DP}(n-t)}{D_{\DP}(t)}=\prod_{i=1}^{\DP-1}\left(\frac{n-t+i}{t+i}\right)\leq\left(\frac{n-t}{t}\right)^{\DP-1},
    \end{equation}
    where the last inequality holds as $n-t\geq t$.
    An immediate consequence is that
    \begin{equation}\label{eq:weak_sym_sing_bound}
        n\geq t+t\DL^{1/(\DP-1)}\geq t\DL^{1/(\DP-1)}.
    \end{equation}
    To prove the theorem we split into two cases depending on the size of the local physical dimension.
    First assume $\DP-1>\frac{t}{8}$.
    Then $\frac{t^2}{\DP-1}< 8t$, and the bound immediately holds by \eqref{eq:weak_sym_sing_bound}.

    Next assume that $\DP-1\leq\frac{t}{8}$.
    In this case, set $u=\left\lfloor\frac{t}{8}\right\rfloor$, so that $\DP-1\leq u$.
    As a consequence of the Casimir bound (\cref{cor:cas_bnd}), $n\geq\frac{t^2}{2(\DP-1)}$.
    Therefore the conditions of \cref{cor:twirl_evs_lb} are satisfied, and $Q_u(\lambda_\ell)\geq e^{-(\DP-1)/2}$ for $0\leq\ell\leq 2u$.
    By \cref{lem:evs_of_packing_op} these are the eigenvalues of $\Phi_u$ on $\mathcal{A}^n_{2u}$.
    As $u\leq\left\lfloor\frac{t}{2}\right\rfloor$, and the code in particular corrects $2\left\lfloor\frac{t}{2}\right\rfloor$ deletions, we can apply the packing bound (\cref{thrm:pack_bound}) with $b=e^{-(\DP-1)/2}$.
    It therefore holds that
    \begin{equation}
        \DL D_{\DP}(u)^2\leq e^{\DP-1} D_{\DP}(n).
    \end{equation}

    Next, we use the inequalities
    \begin{align}
        D_{\DP}(n)&\leq\frac{(n+\DP-1)^{\DP-1}}{(\DP-1)!},\\
        D_{\DP}(u)&\geq\frac{(u+1)^{\DP-1}}{(\DP-1)!}.
    \end{align}
    Substitute these into the packing bound, and take the $(\DP-1)$th root.
    This yields
    \begin{equation}
        n+\DP-1\geq\frac{(u+1)^2}{e\left((\DP-1)!\right)^{1/(\DP-1)}}\DL^{1/(\DP-1)}\geq\frac{t^2}{64e(\DP-1)}\DL^{1/(\DP-1)}.
    \end{equation}
    Here we used that $u+1>\frac{t}{8}$ and that $((\DP-1)!)^{1/(\DP-1)}\leq\DP-1$.
    Finally we note that $n\geq t\geq \DP-1$, so that $n+\DP-1\leq2n$, leading to the final factor of 2 in the bound.
\end{proof}

\begin{proof}[Proof of \cref{thrm:optimal_lower_bound}]
    For brevity write $S=S_{\DP}(\DL,t)$.
    By definition $D_{\DP}(S-t)\geq\DL D_{\DP}(t)$, and in particular $S-t\geq t$.
    By the argument leading to equation~\eqref{eq:weak_sym_sing_bound}, we can immediately conclude that
    \begin{equation}\label{eq:S_lower}
        S\geq t+t\DL^{1/(\DP-1)}.
    \end{equation}
    However by minimality of $S$, it also holds that $D_{\DP}(S-t-1)<\DL D_{\DP}(t)$.
    Then
    \begin{equation}
        \DL>\prod_{i=1}^{\DP-1}\frac{S-t-1+i}{t+i}\geq\left(\frac{S-t}{t+\DP-1}\right)^{\DP-1},
    \end{equation}
    as every factor has numerator at least $S-t$ and denominator at most $t+\DP-1$.
    Therefore
    \begin{equation}\label{eq:S_upper}
        S\leq t+(t+\DP-1)\DL^{1/(\DP-1)}.
    \end{equation}
    Together with \eqref{eq:S_lower} this is \eqref{eq:S_bounds}.
    Multiplying \eqref{eq:S_upper} by $\frac{t}{\DP-1}$, and then using $\DL^{1/(\DP-1)}\geq1$ and $t\DL^{1/(\DP-1)}\leq S$ from \eqref{eq:S_lower}, we find
    \begin{equation}
        \frac{t}{\DP-1}S\leq\frac{t^2}{\DP-1}+\frac{t^2}{\DP-1}\DL^{1/(\DP-1)}+t\DL^{1/(\DP-1)}\leq\frac{2t^2}{\DP-1}\DL^{1/(\DP-1)}+S.
    \end{equation}
    Rearranging we conclude that
    \begin{equation}
        \left(1+\frac{t}{\DP-1}\right)S\leq2\left(S+\frac{t^2}{\DP-1}\DL^{1/(\DP-1)}\right).
    \end{equation}
    Now consider any $(n,\DL,\DP,t+1)$ PI code.
    By the symmetric Singleton bound (\cref{thrm:sym_sing_bound}) and the definition of $S$ we have $n\geq S$, and by \cref{thrm:almost_optimal_scaling} the second term is bounded by $128en$.
    The right hand side is therefore bounded by $2(1+128e)n$, at which point the theorem is proven.
\end{proof}

\section{Proofs for the upper bound}\label{app:upper}
In this appendix, we give the proofs for the upper bound construction appearing in \cref{ch:upper_bound}.

\begin{proof}[Proof of \cref{lem:code_bound_by_sphere}]
    We iteratively build an $\ell^1$ code of the stated size.
    Set $\mathcal{C}_0=\emptyset$ and $\mathcal{D}_0=\mathcal{S}_{\DP,n}$.
    For $i>0$, iteratively pick an arbitrary element $\lambda_i\in\mathcal{D}_{i-1}$, and set $\mathcal{C}_i=\mathcal C_{i-1}\cup\{\lambda_i\}$.
    For $B(\lambda_i,t)$ the ball in $\mathcal{S}_{\DP, n}$ of radius $t$ centered on $\lambda_i$, set $\mathcal{D}_i=\mathcal{D}_{i-1}\setminus B(\lambda_i, t)$.
    Once $\mathcal{D}_i=\emptyset$, stop.
    Each iteration of the above protocol removes at most $V(t,\DP,n)$ elements from the available compositions, i.e. $\lvert\mathcal{D}_i\rvert\geq\lvert\mathcal{D}_{i-1}\rvert -V(t,\DP,n)$.
    We conclude the iteration runs for at least $\kappa=\frac{\lvert\mathcal{S}_{\DP, n}\rvert}{V(t,\DP,n)}=\frac{D_{\DP}(n)}{V(t,\DP,n)}$ iterations.
    Moreover, every $\lambda_i$ lies outside the balls centered on the previously chosen elements, so pairwise all elements in $\mathcal{C}_i$ have distance greater than $t$.
    Therefore the constructed code provides the stated lower bound on the codesize.
\end{proof}

\begin{proof}[Proof of \cref{lem:max_sphere_size}]
    For the first upper bound, let $\mu\in B(\lambda,t)$.
    As the compositions $\mu,\lambda$ have distance at most $t$, there must exist some sequence of moves with length at most $t$ changing $\mu$ into $\lambda$, where each move adds 1 to some entry $\mu_i$ and removes 1 from another entry $\mu_j$.
    Therefore we can write $\lambda=\mu+\alpha-\beta$ with $\alpha,\beta\in\mathcal{S}_{\DP,t}$, where we pad $\alpha$ and $\beta$ by the same composition if fewer than $t$ moves are needed.
    As $\mu=\lambda-\alpha+\beta$ is determined by the pair $(\alpha,\beta)$, we conclude $V(t,\DP,n)\leq D_{\DP}(t)^2$.

    For the second upper bound, write $x_i=\lvert\lambda_i-\mu_i\rvert$ for $i=1,\dots, \DP-1$, and $x_0=2t-\sum_{i=1}^{\DP-1}x_i$.
    Then by $d(\lambda,\mu)\leq t$, we can see that $x_0\geq0$ and thus $x\partition{\DP} 2t$.
    There are at most $2^{\DP-1}$ choices of the signs of $\lambda_i-\mu_i$ for $i=1,\dots,\DP-1$ as well, and $\mu_0$ is fixed by the other data.
    We conclude $V(t,\DP,n)\leq 2^{\DP-1}D_{\DP}(2t)$.
    Therefore
    \begin{equation}
        V(t,\DP,n)\leq 2^{\DP-1}\binom{2t+\DP-1}{\DP-1}\leq\left(2e\left(1+\frac{2t}{\DP-1}\right)\right)^{\DP-1}\leq\left(4e\left(1+\frac{t}{\DP-1}\right)\right)^{\DP-1}.
    \end{equation}
\end{proof}

\begin{proof}[Proof of \cref{lem:AAB_estimate}]
    For brevity write $S=S_{\DP}(\DL,t)$.
    Per definition
    \begin{equation}
        D_{\DP}(s)=\prod_{i=1}^{\DP-1}\frac{s+i}{i}.
    \end{equation}
    Note that $D_{\DP}(s)$ is strictly increasing in $s$.
    By the definition of the symmetric Singleton length, $D_{\DP}(S-t)\geq\DL D_{\DP}(t)>D_{\DP}(t)$.
    We conclude $S> 2t$.
    Now
    \begin{equation}
        \frac{D_{\DP}(n)}{D_{\DP}(S-t)}=\prod_{i=1}^{\DP-1}\frac{n+i}{S-t+i}.
    \end{equation}
    For $i=1,\dots, t$, we have $S-t+i\leq S$ and $n+i\geq n+1\geq16\left(1+\frac{t}{\DP-1}\right)S$, so we can bound
    \begin{equation}\label{eq:prod_term_estim}
        \frac{n+i}{S-t+i}\geq\frac{16\left(1+\frac{t}{\DP-1}\right)S}{S}=16\left(1+\frac{t}{\DP-1}\right).
    \end{equation}

    Next we do a case distinction.
    First assume $t\leq\DP-1$.
    By equation~\eqref{eq:prod_term_estim} it holds that
    \begin{equation}
        \prod_{i=1}^t\frac{n+i}{S-t+i}\geq16^t\geq\binom{2t}{t}^2=\prod_{i=1}^t\left(\frac{t+i}{i}\right)^2,
    \end{equation}
    where we used that $\binom{2t}{t}\leq4^t$ by the binomial formula.
    For $i>t$ we find, using $n\geq 16 S$ by the assumption on $n$, that
    \begin{equation}
        \frac{n+i}{S-t+i}=1+\frac{n-S+t}{S-t+i}\geq1+\frac{6(S-t)}{S-t+i}.
    \end{equation}
    As $S-t>t$, this final term is at least $1+\frac{6t}{t+i}$, which in itself is bounded from below by $\left(1+\frac{t}{i}\right)^2$ as $i>t$.
    Altogether we conclude that
    \begin{equation}
        \frac{D_{\DP}(n)}{D_{\DP}(S-t)}\geq\prod_{i=1}^{\DP-1}\left(
        \frac{t+i}{i}\right)^2=D_{\DP}(t)^2.
    \end{equation}

    Next assume $t>\DP-1$. Every index $1\leq i\leq\DP-1$ satisfies $i\leq t$, so~\eqref{eq:prod_term_estim} applies to every factor in the ratio.
    Multiplying these $\DP-1$ inequalities gives
    \begin{equation}
        \frac{D_{\DP}(n)}{D_{\DP}(S-t)}\geq \left(16\left(1+\frac{t}{\DP-1}\right)\right)^{\DP-1}\geq \left(\frac{16t}{\DP-1}\right)^{\DP-1}.
    \end{equation}

    We now bound $2^{\DP-1}D_{\DP}(2t)$ by the last expression.
    Since $t>\DP-1$, we have $1\leq 2t/(\DP-1)$. Thus for every $1\leq i\leq\DP-1$,
    \begin{equation}
        \frac{2t+i}{i}=\frac{2t}{i}+1\leq\frac{2t}{i}+\frac{2t}{\DP-1}=\frac{2t}{\DP-1}\frac{\DP-1+i}{i}.
    \end{equation}
    Multiplying over all $\DP-1$ factors, we get
    \begin{equation}
        D_{\DP}(2t)=\prod_{i=1}^{\DP-1}\frac{2t+i}{i}\leq\left(\frac{2t}{\DP-1}\right)^{\DP-1}\prod_{i=1}^{\DP-1}\frac{\DP-1+i}{i}=\left(\frac{2t}{\DP-1}\right)^{\DP-1}D_{\DP}(\DP-1).
    \end{equation}
    By the binomial theorem $D_{\DP}(\DP-1)=\binom{2(\DP-1)}{\DP-1}\leq 4^{\DP-1}$.
    Therefore
    \begin{equation}
        2^{\DP-1}D_{\DP}(2t)\leq 2^{\DP-1}\left(\frac{2t}{\DP-1}\right)^{\DP-1}4^{\DP-1}=\left(\frac{16t}{\DP-1}\right)^{\DP-1}\leq\frac{D_{\DP}(n)}{D_{\DP}(S-t)}.
    \end{equation}
\end{proof}
\end{document}